\documentclass[]{JFM-FLM_Au}

\lefttitle{Andrew Cleary and Tamer A.\,Zaki}
\righttitle{Journal of Fluid Mechanics}

\title{Non-unique interpretations of turbulence measurements using dynamics-guided diffusion}

\author{Andrew Cleary\aff{1} 
\and Tamer A.\,Zaki\aff{1}}

\affiliation{\aff{1} Department of Mechanical Engineering, Johns Hopkins University, Baltimore, MD 21218, USA}
\corresau{Tamer A. Zaki, \email{t.zaki@jhu.edu}}

\usepackage{bm}
\usepackage{amsmath}

\DeclareMathOperator*{\s}{{\sim}}
\newcommand{\ns}{\zeta}

\begin{document}
\maketitle

\begin{abstract}


Data assimilation (DA) seeks to interpret sparse observations of a turbulent flow to estimate all the spatio-temporal scales of motion.
However, not all flow structures are observable from limited measurements, so this inverse problem can be ill-posed and may admit non-unique solutions. 
To identify these unobservable flow structures, we formulate a novel Navier-Stokes-guided generative diffusion model. The diffusion model samples flow states from a learned prior of the turbulent attractor, conditioned on the available spatio-temporal observations. 
The conditioning strongly enforces the Navier-Stokes equations to guide the sampling process towards flow states consistent with the observations and the dynamics.
We analyse an ensemble of these sampled flow states to identify the unobservable flow structures from coarse-grained measurements of two-dimensional Kolmogorov flow at a moderately high Reynolds number of $Re = 400$.
The unobservability of these flow structures is explained by their correlation with regions of strong vorticity-gradient production or slow strain-dominated flow, their lack of influence on the sensors, and their orthogonality to the leading observability and the linear instability modes of the system.
We also present the first set of non-unique solutions on the turbulent attractor that are consistent with a single set of available observations.
The results demonstrate the potential of learned turbulent priors to design novel measurement strategies informed by flow structure observability, improve reconstruction accuracy and enable uncertainty quantification in high-consequence data assimilation problems.


\end{abstract}



\section{Introduction}
\label{sec:intro}



A fundamental question in the study of turbulence is whether the flow state and its evolution can be accurately estimated from a sparse set of spatio-temporal observations. 
From a forward perspective, we are concerned with the energetic modes that dominate the dynamics, such as the near-wall cycle of stream-wise rolls and streaks \citep{Hamilton_Kim_Waleffe_1995}.
In the dual perspective on turbulence, we identify the modes that influence the measurements, and hence can be inferred from the observations \citep{zaki2025}.
For example, the observable flow structures from surface measurements can be identified in wall-bounded turbulence \citep{Suzuki_Hasegawa_2017, encinar2019}.
These observability modes depend on the time horizon over which the measurements are sampled, and are expected to align with the most energetic forward modes for long time horizons \citep{wang2022observable}.
Two important, yet relatively unexplored areas are the non-uniqueness of the interpretation of sparse spatio-temporal measurements and which flow structures are not observable from these measurements.
We introduce a dynamics-guided generative sampling approach to discover non-unique interpretations of sparse measurements in two-dimensional forced turbulence, and to compute the unobservable flow structures from sparse spatio-temporal measurements.

Sparse measurements of the flow, or of a reference solution, cannot in general determine all the spatio-temporal scales of motion in turbulence.
Continuous data assimilation and synchronization studies \citep{pecora1990} can reveal the spatial scales that must be observed to fully describe a turbulent flow. 
For instance, a critical length scale of approximately $5\pi\eta_K$ has been identified in three-dimensional homogeneous turbulence \citep{lalescu2013, li2020small}, where $\eta_K$ is the Kolmogorov length scale.
In forced two-dimensional turbulence, synchronization occurs when all the Fourier modes with wavenumber $k \leq k_f$ are observed, where $k_f$ is the forcing wavenumber \citep{Inubushi_Caulfield_2026}.
Similarly in three-dimensional channel flow, the critical sensor resolution for synchronization was found to be related to the Taylor microscale \citep{Wang_Zaki_2022}.

When sensors are coarser than these critical resolutions, or do not sample continuously in time, there may be sets of non-unique solutions that are consistent with the measurements, and flow structures that cannot be observed from the sparse observations.
The unobservable modes are challenging to identify because they have a negligible influence on the sensors over the entire observation time horizon. 
The ability to identify non-unique solutions of the data-assimilation problem, to estimate the unobservable flow structures, and to quantify the uncertainty in the assimilation estimates is crucial in high-consequence or high-risk turbulence problems, such as extreme weather prediction \citep{sun2025can}. 

\begin{figure}
    \centering
    \includegraphics[width=0.65\linewidth]{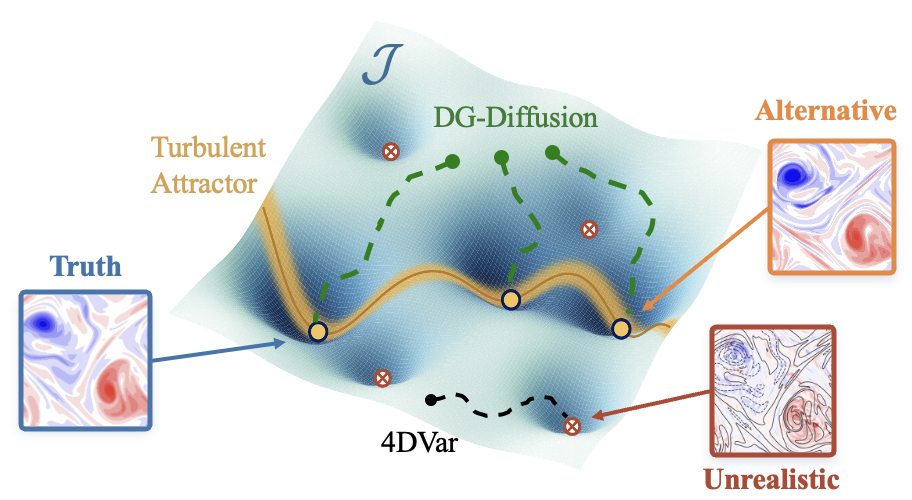}
    \caption{A schematic of the landscape of the DA cost function $\mathcal{J}$ and its intersection with the turbulent attractor. DG-Diffusion targets minima of the DA cost function on the turbulent attractor, while 4DVar is typically trapped in unrealistic local minima.}
    \label{fig:fig0}
\end{figure}

However, these needs are unmet by the classical adjoint-variational DA approach (4DVar) \citep{le1986variational}.
In 4DVar, the governing dynamical equations are strongly enforced when variationally optimizing a cost function for the initial flow state of the solution that is most consistent with the measurements in the $L_2$ norm, as shown in figure \ref{fig:fig0}.
Recently, 4DVar has been applied to the estimation of the inner scales of wall turbulence from outer measurements, the full flow state from wall shear stresses and pressure \citep{wang2021state}, and the small scales of three dimensional Kolmogorov flows from coarse measurements \citep{li2020small}, among other turbulent assimilation settings.
While the most observable flow structures of the reference turbulent solution can be identified by the leading eigenvectors of the local curvature of the cost function \citep{wang2022observable, cleary2026}, the least observable flow structures are more difficult to estimate. 
In all these studies, for every set of spatio-temporal measurements, 4DVar furnishes a single estimate of the state, as opposed to samples from the posterior distribution that are consistent with the measurements.
Ad-hoc choices can be made to estimate multiple initial flow states, for example by using different approaches to initialize 4DVar.
However, these choices do not correspond to a formal sampling from a probability distribution of admissible flow states, so quantifying the uncertainty in the flow states from an ensemble of estimated states is not well justified.

Attempts have been made to address some of these limitations of 4DVar by approximately characterizing the posterior distribution of flow states conditional on the available observations, for example in Reynolds-averaged Navier-Stokes turbulence modelling \citep{PAPADIMITRIOU2015, dow2011, casanova2026, singh2016}. 
A common approach is the Laplace approximation \citep{JUNIPER2022}, which assumes that this posterior is locally Gaussian at the flow state that is estimated by 4DVar.
In this Gaussian approximation, the posterior covariance is the inverse Hessian of the 4DVar cost function evaluated at the estimated flow state.
However, for nonlinear turbulent systems, the posterior may be non-Gaussian or multimodal, and a second-order adjoint calculation is computationally expensive. 
Moreover, the resulting uncertainty estimates depend strongly on the assumed prior distribution, which is particularly difficult to specify for high-dimensional, non-parametric turbulent fields.

The difficulty to specify a prior distribution on the turbulent attractor motivates the use of deep generative models that excel at generating remarkably realistic samples from such high-dimensional probability distributions \citep{vandenoord2016, goodfellow2014, kingma2018, razavi2019}.
In particular, diffusion models \citep{ho2020, song2021} have emerged as a prominent choice for image generation tasks, with superior image diversity and realism as well as training stability over generative adversarial networks \citep{dhariwal2021}.
The sampling process of diffusion models can also be guided to generate samples from the posterior distribution of flow states conditioned on constraints or observations \citep{chung2022diffusion}.
In turbulence, this conditional sampling capability has been applied to super-resolve coarse measurements to high-fidelity, synthetic trajectories in two-dimensional Kolmogorov flow \citep{SHU2023, li2024, parker2026}, three-dimensional wall-bounded turbulence \citep{Du2024} and plane Couette flow \citep{steinbrenner2026}.
However, these sampled synthetic trajectories do not satisfy the governing equations, despite recent advances in physics-constrained generation \citep{li2026}. 

Identifying multiple solutions of the DA problem and the unobservable flow structures from sparse spatio-temporal measurements requires a sampler that enforces the Navier-Stokes equations, and as such generates dynamically consistent solutions conditional on the measurements. 
To achieve this objective, we introduce a dynamics-guided diffusion model (DG-Diffusion) that combines a learned diffusion prior with adjoint variational assimilation.
The diffusion model prior favours realistic flow states on the turbulent attractor, while the assimilation guides the samples such that their Navier-Stokes evolution is consistent with the measurements, as shown in figure \ref{fig:fig0}. 
The resulting generated flow states are samples from the posterior distribution of initial flow states conditional on the spatio-temporal measurements.  Identifying unobservable flow structures from an ensemble of such sampled flow states is then well justified.
The flow structures with high variance across the ensemble will indicate these unobservable modes of the assimilation problem.
Non-unique clusters of solutions that all satisfy the same set of spatio-temporal measurements can also be identified from such an ensemble of initial flow states, as visualized by the `Truth' and `Alternative' solutions in figure \ref{fig:fig0}.

In \S\ref{sec:comp_approach}, we outline the flow configuration studied, summarize the 4DVar approach and introduce the dynamics-guided generative sampling framework. 
In \S\ref{sec:results}, we consider two measurement resolutions: one sufficiently fine to yield a single cluster of solutions to the DA problem and one that is coarser.
In \S\S\ref{sec:accuracy}--\ref{sec:amp_and_obs}, we analyse the unobservable modes of the single cluster of solutions identified under the former measurement configuration. 
In \S\ref{sec:nonunique}, we discover non-unique clusters of solutions under the coarser measurement configuration. In \S\ref{sec:poor_prior}, we investigate the influence of the dynamics guidance of the prior, and we conclude in \S\ref{sec:conclusion}.

\section{Computational Approach}
\label{sec:comp_approach}

\subsection{Flow configuration}
\label{sec:kf}

We study monochromatically forced two-dimensional turbulence in a square doubly periodic domain, known as Kolmogorov flow \citep{Chandler2013}. 
The flow state is represented by the out-of-plane vorticity, $\omega = \partial_x v - \partial_y u$, which satisfies the Navier-Stokes equations
\begin{equation}
    \partial_t \omega + \bm{u} \cdot \boldsymbol\nabla{\omega} = \frac{1}{Re} \nabla^2 \omega - k_f \cos {k_f y},
    \label{eq:kf_eq}
\end{equation}
where $\bm{u} = (u,v)$ denotes the velocity field.
We non-dimensionalize the governing equations using the characteristic length scale $1/k^* = L^* / 2\pi$, corresponding to the inverse of the fundamental wavenumber, where dimensional quantities are indicated by an asterisk.
The characteristic time scale is chosen as $1/\sqrt{k^*\chi^*}$, with $\chi^*$ denoting the forcing amplitude in the momentum equations. 
Under this scaling, the Reynolds number is given by $Re \coloneq \sqrt{\chi^*/k^{*3}}/\nu$, where $\nu$ is the kinematic viscosity.
Throughout this study, the forcing wavenumber is fixed at $k_f=4$.
Since Kolmogorov flow enters an asymptotic dynamical regime for $Re \gtrsim 50$ \citep{Cleary_Page_2025}, we focus on $Re = 400$ in this work, well into this asymptotic regime. 

The flow is simulated using the pseudo-spectral solver of \texttt{JAX-CFD} \citep{Kochkov2021, LCspectral}. 
As this solver is written in \texttt{JAX} \citep{jax2018github}, gradients of the time-forward map $f^t$ of \eqref{eq:kf_eq} can be computed efficiently via automatic differentiation.
The spatial resolution is set to $N_x \times N_y = 512 \times 512$.

\subsection{Variational data assimilation}
\label{sec:4dvar}

The goal of the data assimilation procedure is to recover an initial condition $\omega_0^*$ whose evolution under \eqref{eq:kf_eq} is consistent with a set of measurements $m_i^R = \mathcal{M}(\omega^R_i)$ obtained from a reference trajectory $\omega^R$.
Measurements are available at discrete times $t_i = i\Delta t$ over the interval $t_i \in [0, T]$.
The estimation problem is formulated as the minimization of a cost function of the discrepancy between the estimated and true measurements,
\begin{equation}
    \mathcal{J}(\omega_0) = \frac{1}{2} \sum_{i} \left\| \mathcal{M}(\omega_i) - m^R_i \right\|^2,
\label{eq:da_cost}
\end{equation}
subject to the dynamical constraint $\omega_i = f^{t_i}(\omega_0)$.

The observation operator $\mathcal{M}$ is defined as a spatial coarsening map $\mathcal{M}: \mathbb{R}^{N_x \times N_y} \to \mathbb{R}^{N_x/F_x \times N_y/F_y}$ which retains every $F_x^{\text{th}}$ and $F_y^{\text{th}}$ grid point in the $x$ and $y$ directions, respectively.
Temporal observations are sampled with interval $\Delta t=M\delta t$, where $\delta t$ denotes the numerical simulation time step.
A coarsening factor of $F_x = F_y = M=64$ is used for the majority of this manuscript, yielding $8\times 8$ measurements every 64 numerical time steps.
This sensor spacing is $\Delta x = \Delta y \approx 15 \eta_\omega$, where $\eta_\omega$ is the Kraichnan length scale below which viscosity dominates and strongly dissipates the enstrophy from the forward cascade \citep{kraichnan1967}.
This sensor spacing also equals the synchronization length scale in two-dimensional turbulence $l_c^{2D} = \pi / k_f$ \citep{Inubushi_Caulfield_2026}.
The measurements are subsampled in time, and hence synchronization is not possible.
The temporal resolution of the measurements is $\Delta t \approx 0.51 \eta_\omega / u_{rms}$, where $u_{rms}$ is the root-mean-square velocity of the flow.
The sweeping time scale $\eta_\omega / u_{rms}$ is the typical time required for the large-scale flow to advect a fluid element by one Kraichnan length scale.
The assimilation time horizon over which the measurements are observed is set to $T \approx 0.7T_L$, where $T_L$ is the Lyapunov timescale.
We will also use a sparser measurement configuration to search for non-unique solutions in \S\ref{sec:nonunique}. 
Table \ref{tab:tab1} summarizes both of the measurement configurations.

\begin{table}
  \centering
  \begin{tabular}{l|ccccccc}
     & $F_x$ & $F_y$ & $M$ & $\Delta x / \eta_\omega$ & $\Delta y / \eta_\omega$  & $\Delta t\,u_{rms} / \eta_\omega $ & $ T / T_L$ \\
    \hline
    Single cluster      & 64 & ~~64  & ~~~~64   & 15 & 15  & 0.51 & 0.70 \\
    Non-unique clusters  & 64 & 128 & 1024 & 15 & 30  & 8.20 & 0.35\\
  \end{tabular}
  \caption{The two measurement configurations at $Re = 400$.}
  \label{tab:tab1}
\end{table}

The gradient of \eqref{eq:da_cost} can be computed by solving the adjoint system,
\begin{subequations}
\begin{align}
\frac{\partial \omega^{\dagger}}{\partial \tau} + J(\psi, \omega^\dagger)  - \frac{1}{Re} \nabla^2 \omega^{\dagger} + \psi^{\dagger} &= \frac{\mathcal{D} \mathcal{J}}{\mathcal{D}\omega} \, , \\ 
\nabla^2 \psi^{\dagger} - J(\omega, \omega^\dagger) &= \frac{\mathcal{D} \mathcal{J}}{\mathcal{D}\psi} \, , 
\end{align}
\label{eq:ad_both}%
\end{subequations}
backwards in time, where $\tau := T - t$, $\psi$ is the streamfunction and $J(\psi, \omega) = \frac{\partial \psi}{\partial x} \frac{\partial \omega}{\partial y} - \frac{\partial \psi}{\partial y} \frac{\partial \omega}{\partial x} $ \citep[for a full derivation, see][]{cleary2026}.
The adjoint vorticity field evaluated at the initial time $\omega^{\dagger}(t = 0)$ provides the gradient of the cost function with respect to the initial condition $\omega_0$,
\begin{equation}
    \frac{\mathscr D \mathcal J}{\mathscr D \omega_0} = \omega^{\dagger}(t = 0),
    \label{eq:GradJ}
\end{equation}
which may then be used to update $\omega_0$ in a descent direction that reduces the measurement mismatch.
Rather than numerically solving the continuous adjoint equations \eqref{eq:ad_both}, we compute the gradient of \eqref{eq:da_cost} using automatic differentiation.
The cost function is then minimized using the Adam optimizer \citep{kingma2017adam} for 500 optimization iterations with an initial learning rate of $0.2$.
The initial guess of $\omega_0$ in the standard 4DVar is an interpolation of the measurements at $t = 0$.

\subsection{Diffusion models}
\label{sec:sampling}

\begin{figure}
    \centering
    \includegraphics[width=\linewidth]{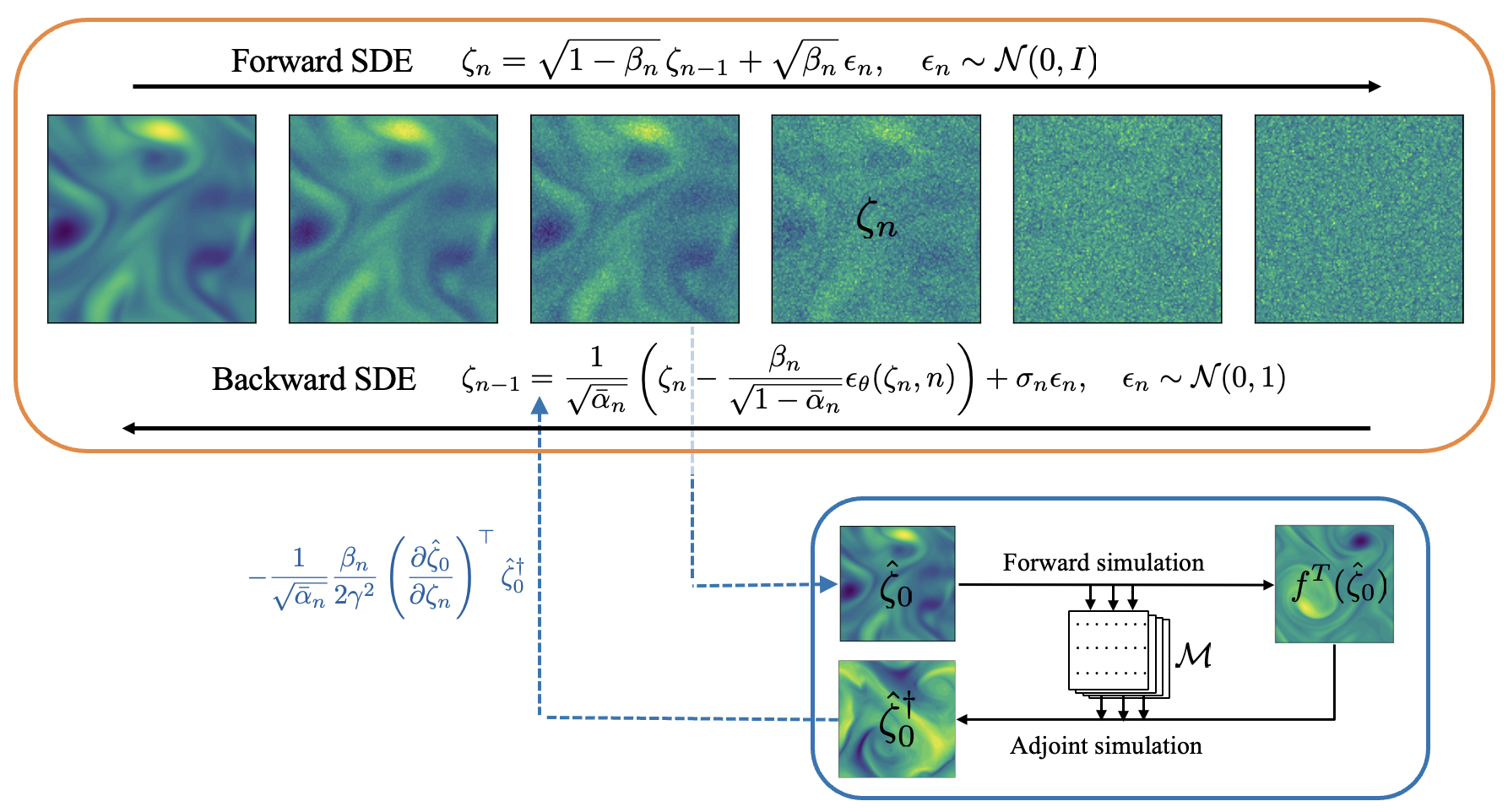}
    \caption{A schematic of the DG-Diffusion approach. (Orange box) The forward and backwards processes of the unconditional diffusion model are shown. (Blue box) An adjoint computation at every reverse step conditions the sampling on the available observations. }
    \label{fig:fig1}
\end{figure}

We employ denoising diffusion probabilistic models \citep[DDPMs,][]{ho2020} to sample from the prior distribution of turbulent flow states $q(\omega_0)$, or specifically the vorticity field of Kolmogorov flow.
The DDPM framework comprises of a forward process $q(\ns_n | \ns_{n-1})$ to gradually transform the vorticity field into Gaussian noise, and a learned reverse process $q_{\theta}(\ns_{n-1} | \ns_n)$ to reconstruct a Kolmogorov flow state from Gaussian noise. 
For clarity, we will denote intermediate noisy states by $\ns_n$, and the denoised vorticity sample of the initial condition of the flow solution by $\ns_0 = \omega_0$.
We will reserve subscript $n$ for algorithmic diffusion time $\ns_n$ and subscript $i$ for dynamical time $\omega_i = f^{t_i}(\omega_0)$.
The forward and reverse processes are shown in the orange box in figure \ref{fig:fig1}.

The forward noising of the vorticity field has a transition kernel defined by 
\begin{equation}
    q(\ns_n \mid \ns_{n-1}) = \mathcal{N}\left(\ns_n; \sqrt{1-\beta_n}\,\ns_{n-1}, \beta_n I \right),
\end{equation}
where $\{\beta_n\}_{n=1}^{n=N}$ is a prescribed noising schedule.
The noised state $\ns_n$ at diffusion iterate $n$ is directly related to the clean flow state $\ns_0$ by
\begin{equation}
    \ns_n = \sqrt{\bar{\alpha}_n}\,\ns_0 + \sqrt{1-\bar{\alpha}_n}\,\epsilon, 
\quad \epsilon \s \mathcal{N}(0, I),
\label{eq:xn_from_x0}
\end{equation}
where $\alpha_n = 1 - \beta_n$ and $\bar{\alpha}_n = \prod_{s=1}^n \alpha_s$.
The distribution of the terminal noised state $\ns_N$ is approximately $\mathcal{N}(0, I)$ for a sufficiently large $N$ and an appropriately chosen $\beta_n$ schedule. 

By parametrizing and learning a reverse transition kernel
$q_{\theta}(\ns_{n-1} \mid \ns_n)$ with a neural network, the reverse process aims to generate samples of vorticity $\ns_0 \sim q(\omega_0)$ by iteratively
de-noising an initial Gaussian sample $\ns_N \sim \mathcal{N}(0,I)$.
The marginal reverse kernel $q(\ns_{n-1} \mid \ns_n)$ depends on the
unknown data distribution $q(\ns_0)$ and is generally intractable.
However, the posterior of the forward process conditioned on the clean sample of Kolmogorov flow $\ns_0$ is analytically tractable:
\begin{equation}
    q(\ns_{n-1} \mid \ns_n, \ns_0)
    =
    \frac{
    q(\ns_n \mid \ns_{n-1}, \ns_0)\,
    q(\ns_{n-1} \mid \ns_0)
    }{
    q(\ns_n \mid \ns_0)
    }
    =
    \frac{
    q(\ns_n \mid \ns_{n-1})\,
    q(\ns_{n-1} \mid \ns_0)
    }{
    q(\ns_n \mid \ns_0)
    },
\end{equation}
where the second equality follows from the Markov property of the
forward noising process. This posterior is Gaussian,
\begin{equation}
    q(\ns_{n-1} \mid \ns_n, \ns_0)
    =
    \mathcal{N}\left(
    \ns_{n-1};
    \tilde{\mu}_n(\ns_n,\ns_0),
    \tilde{\beta}_n I
    \right),
\end{equation}
where
\begin{equation}
    \tilde{\mu}_n(\ns_n, \ns_0) =
    \frac{\sqrt{\bar{\alpha}_{n-1}}\,\beta_n}
    {1-\bar{\alpha}_n}\ns_0
    +
    \frac{\sqrt{\alpha_n}(1-\bar{\alpha}_{n-1})}
    {1-\bar{\alpha}_n}\ns_n,
    \qquad
    \tilde{\beta}_n =
    \frac{1-\bar{\alpha}_{n-1}}
    {1-\bar{\alpha}_n}\,\beta_n.
\end{equation}
As $\ns_0$ is not known a priori for the reverse process, DDPMs learn a parametrized form of $\epsilon = \epsilon_{\theta}(\ns_n,n)$ in \eqref{eq:xn_from_x0}, such that the denoised estimate of the vorticity field at each diffusion step is
\begin{equation}
    \hat{\ns}_0 = \frac{1}{\sqrt{\bar{\alpha}_n}} 
\left(\ns_n - \sqrt{1-\bar{\alpha}_n}\,\epsilon_{\theta}(\ns_n, n) \right).
\label{eq:x0_hat}
\end{equation}
The parametrized reverse kernel is then defined by
\begin{equation}
    q_{\theta}(\ns_{n-1} \mid \ns_n) = \mathcal{N}\left(\ns_{n-1}; \tilde{\mu}_n(\ns_n, \hat{\ns}_0), \sigma^2_n I \right),
\end{equation}
where we set $\sigma_n^2 = \beta_n$ following the original DDPM formulation by \citet{ho2020}.
This learned kernel yields the explicit learned reverse process
\begin{equation}
    \ns_{n-1} =
\frac{1}{\sqrt{\alpha_n}} \left(
\ns_n - \frac{\beta_n}{\sqrt{1-\bar{\alpha}_n}} \epsilon_\theta(\ns_n,n)
\right)
+ \sigma_n \epsilon,
\quad \epsilon \s \mathcal{N}(0, I),
\label{eq:ddpm_reverse}
\end{equation}
to generate unconditional vorticity samples from the turbulent prior, as shown by the orange box in figure \ref{fig:fig1}.
The de-noising network is trained with the standard simplified objective function
\begin{equation}
    \mathcal{L}(\theta) = \mathbb{E}_{n,\ns_0,\epsilon} \left[ 
\left\| \epsilon - \epsilon_\theta(\ns_n, n) \right\|^2
\right],
\end{equation}
where $n$ is sampled uniformly from $\{1, \dots, N\}$, $\ns_0 \s q(\omega_0)$ and $\epsilon \s \mathcal{N}(0, I)$.
The network is based on the U-Net architecture \citep{ronneberger2015} as commonly used in diffusion models, with periodic padding for the convolutional layers to respect the periodic boundary conditions. 
Full details of the training data generation, the network architecture and training hyperparameters are provided in appendix \ref{app:network}.

\subsection{Dynamics-guided generative sampling}
\label{sec:c_sampling}

While the reverse process outlined in \S\ref{sec:sampling} samples the vorticity field from the prior distribution $q(\omega_0)$, we wish to sample the initial vorticity field of a Kolmogorov flow trajectory from the posterior distribution conditioned on spatio-temporal measurements from a reference trajectory $q(\omega_0 \mid \bm{m}^R)$. 
In this section, we will describe how the governing equations \eqref{eq:kf_eq} are strongly enforced when guiding the generative sampling.
The blue box in figure \ref{fig:fig1} visualizes this guidance by the dynamics, which we term DG-Diffusion.
We begin by introducing the score function interpretation of the reverse process \citep{song2019, song2021}.
\citet{anderson1982} showed that if the score functions
\begin{equation}
    s(\ns_n, n) = \nabla_{\ns_n} \log q(\ns_n)
\end{equation}
are known at every diffusion iterate $n$, where $q(\ns_n)$ is the distribution of the noisy vorticity state at diffusion iterate $n$, then the forward process can be reversed to generate vorticity field samples from $q(\ns_0)$.
\citet{song2021} showed that the score function interpretation is equivalent to the DDPM formulation, with 
\begin{equation}
    s(\ns_n, n) = -\frac{\epsilon_\theta(\ns_n,n)}{\sqrt{1-\bar{\alpha}_n}},
\end{equation}
such that \eqref{eq:ddpm_reverse} becomes
\begin{equation}
    \ns_{n-1}
= \frac{1}{\sqrt{{\alpha}_n}}
\left[
\ns_n + \beta_n \nabla_{\ns_n} \log q(\ns_n)
\right]
+ \sigma_n \epsilon,
\quad \epsilon \s \mathcal{N}(0,I).
\end{equation}
Thus, knowing the posterior score function,
\begin{equation}
    \nabla_{\ns_n} \log q(\ns_n \mid \bm{m}^R)
= \nabla_{\ns_n} \log q(\ns_n)
+ \nabla_{\ns_n} \log q(\bm{m}^R \mid \ns_n),
\end{equation} 
at every diffusion iterate enables generative sampling of vorticity fields from the desired posterior distribution. 
As the score function is approximated by the pre-trained network, it remains to compute the score function of the likelihood distribution. 
We assume that the reference measurements are distributed according to
\begin{equation}
    \bm{m}^R \s \mathcal{N}\left(\bm{\mathcal{M}}(\omega^R_0), \gamma^2 I\right),
\end{equation}
where $\bm{\mathcal{M}}(\omega^R_0) = [\dots, \mathcal{M}(f^{t_i}(\omega^R_0)), \dots]$ are the measurements collected from the reference trajectory seeded by $\omega^R_0$.
The likelihood of the measurements given a denoised sample $\ns_0 \s q(\omega_0)$ is then the Gaussian distribution
\begin{equation}
    q(\bm{m}^R \mid \ns_0) = \mathcal{N}\left(\bm{\mathcal{M}}(\ns_0), \gamma^2I\right).
    \label{eq:likelihood}
\end{equation} 
To compute the likelihood at diffusion iterate $n$, we make the diffusion posterior sampling approximation \citep{chung2022diffusion}
\begin{equation}
    q(\bm{m}^R \mid \ns_n) \approx q(\bm{m}^R \mid \hat{\ns}_0),
\end{equation}
as no explicit relationship exists between $\bm{m}^R$ and the noisy vorticity states $\ns_n$. 
This approximation yields the likelihood score function
\begin{align*}
    \nabla_{\ns_n} \log q(\bm{m}^R \mid \hat{\ns}_0) &= -\frac{1}{2\gamma^2}  \nabla_{\ns_n} \left\| \bm{m}^R - \bm{\mathcal{M}}(\hat{\ns}_0) \right\|^2 \\
    &= -\frac{1}{2\gamma^2} \left(\frac{\partial \hat{\ns}_0}{\partial \ns_n}\right)^{\top} \nabla_{\hat{\ns}_0} \left\| \bm{m}^R - \bm{\mathcal{M}}(\hat{\ns}_0) \right\|^2 \\
    &= -\frac{1}{2\gamma^2} \left(\frac{\partial \hat{\ns}_0}{\partial \ns_n}\right)^{\top} \hat{\ns}_0^{\dagger},
\end{align*}
where $\hat{\ns}_0^{\dagger}$ is the corresponding adjoint variable at the initial trajectory time, as introduced in \S\ref{sec:4dvar}.
The posterior score function 
\begin{equation}
    \nabla_{\ns_n} \log q(\ns_n \mid \bm{m}^R) \approx s(\ns_n, n)
- \frac{1}{2\gamma^2} \left(\frac{\partial \hat{\ns}_0}{\partial \ns_n} \right)^{\top}\hat{\ns}_0^{\dagger}
\end{equation}
then drives the reverse process
\begin{equation}
    \ns_{n-1}
= \frac{1}{\sqrt{{\alpha}_n}}
\left(
\ns_n 
+ \beta_n s(\ns_n,n)
- \frac{\beta_n}{2\gamma^2} \left(\frac{\partial \hat{\ns}_0}{\partial \ns_n} \right)^{\top}\hat{\ns}_0^{\dagger}
\right)
+ \sigma_n \epsilon,
\quad \epsilon \s \mathcal{N}(0,I)
\end{equation}
to generate Navier-Stokes-guided samples of vorticity fields from the target posterior distribution.

In practice, we found it beneficial to dynamically balance the contributions from the prior score function $s_n \coloneq s(\ns_n, n)$ and the likelihood score function $g_n \coloneq \left(\frac{\partial \hat{\ns}_0}{\partial \ns_n} \right)^{\top} \hat{\ns}_0^{\dagger}$.
At each diffusion iterate $n$, $g_n$ was scaled to have the same norm as $s_n$
\begin{equation}
    \tilde{g}_n = \frac{\| s_n \| g_n}{ \|  g_n  \|}.
\end{equation}
This rescaled likelihood score function was further scaled elementwise by the Adam optimizer \citep{kingma2017adam} at each iterate $n$
\begin{equation}
    \hat{\tilde{g}}_n = \frac{\hat{m}_n}{\sqrt{\hat{v}_n}+\varepsilon},
\end{equation}
where $\hat{m}_n$ and $\hat{v}_n$ are the de-biased first and second moment estimates of $\tilde{g}_n$. 
The remaining prefactor of the likelihood score function $\lambda = \frac{1}{2\gamma^2}$ is treated as a tunable hyperparameter equivalent to the initial learning rate of Adam. 
The final reverse process used in practice is
\begin{equation}
    \ns_{n-1}
= \frac{1}{\sqrt{{\alpha}_n}}
\left(
\ns_n 
+ \beta_n \left( s_n
- \lambda \hat{\tilde{g}}_n  \right)
\right)
+ \sigma_n \epsilon,
\quad \epsilon \s \mathcal{N}(0,I).
\label{eq:reverse_practice}
\end{equation}

With this process, we can sample white noise and generate vorticity fields whose Navier-Stokes evolutions reproduce the available measurements. 
These initial fields are samples from the posterior distribution, and hence much more realistic than estimates generated by assimilation schemes like 4DVar.
Estimates by 4DVar are corrupted by erroneous small-scale velocity artefacts that limit the reconstruction accuracy \citep{wang2021state}. 
Recent data-driven work has mitigated these artefacts by interpreting the measurements in latent space, resulting in an improvement in estimation accuracy of up to two orders of magnitude in Kolmogorov flow \citep{cleary2026}.
As the small-scale artefacts are non-physical, we conclude that these estimates are not on the turbulent attractor, as visualized in figure \ref{fig:fig0}.
In DG-Diffusion, the learned prior on the turbulent attractor ensures that realistic turbulent states are generated, thereby suppressing these artefacts.

By sampling multiple realizations of the initial white noise, we can generate an ensemble of samples from the posterior.
The unobservable modes can be identified by computing the flow structures that vary strongly across the ensemble. 
Non-unique solutions that are consistent with the same set of measurements can also be discovered from the ensemble, corresponding to a multimodal posterior distribution of flow states. 
As such, DG-Diffusion is a novel variational data-driven assimilation approach that addresses the need for uncertainty-aware flow estimation, while also improving the estimation accuracy of the state-of-the-art methods.




\section{Results}
\label{sec:results}

\subsection{Unconditional sampling}
\label{sec:results_uncond}

We begin by assessing the ability of the diffusion model to generate samples from the prior distribution of Kolmogorov flow. All results herein are presented for $Re = 400$. 


\begin{figure}
    \centering
    \includegraphics[width=0.9\linewidth]{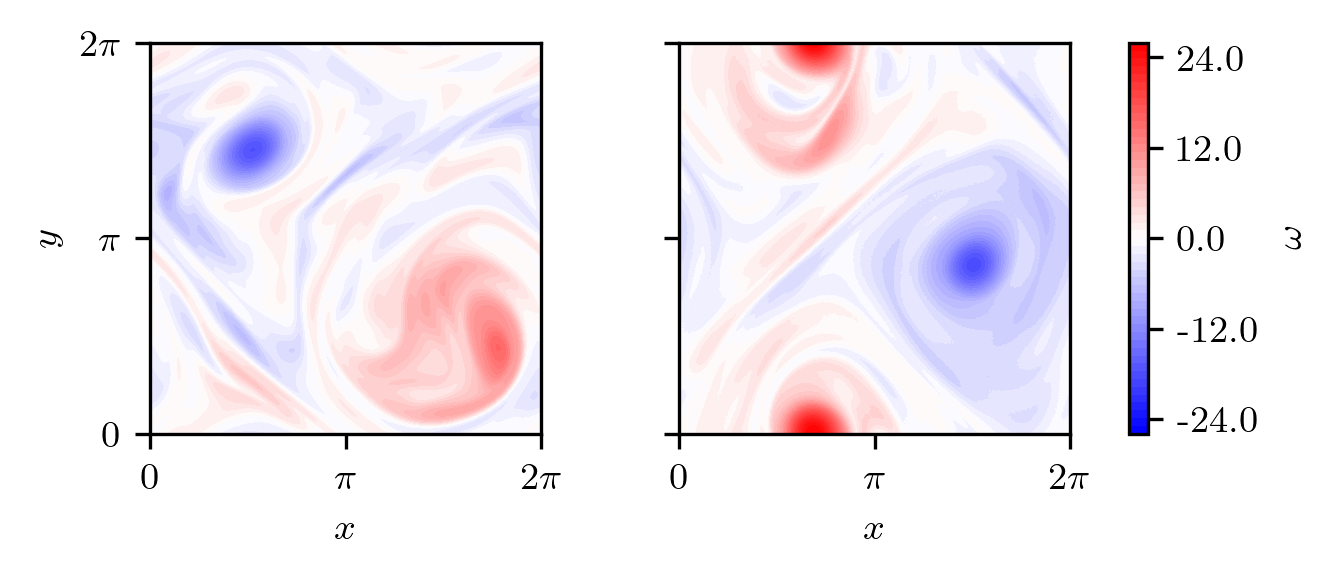}
    \caption{Contours of the out-of-plane vorticity of (left) a turbulent flow state sampled from a long-time trajectory compared to (right) an unconditionally sampled state.}
    \label{fig:fig2}
\end{figure}

\begin{figure}
    \centering
    \includegraphics[width=\linewidth]{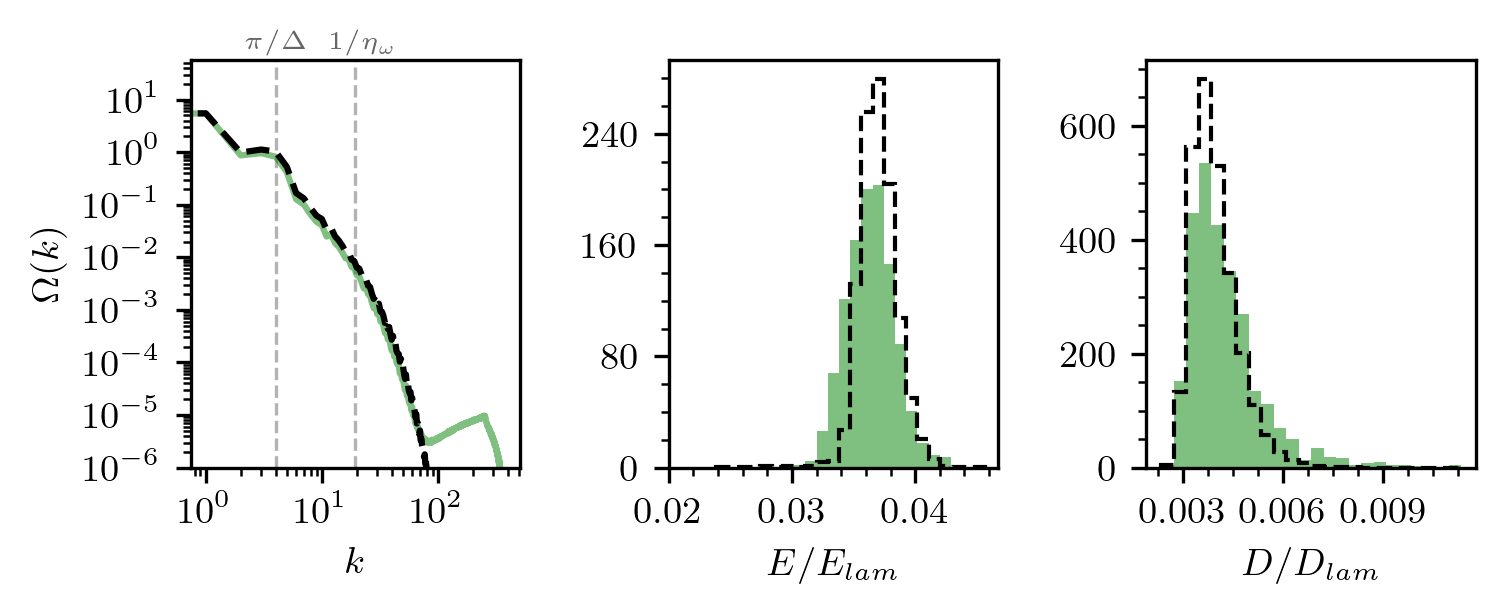}
    \caption{From left to right: the enstrophy spectrum $\Omega$ and probability density functions of kinetic energy $E$ and dissipation $D$ (both normalized by their respective laminar values) are shown for the (green) unconditionally generated samples and the (dashed black) reference turbulent data sampled from long-time trajectories. }
    \label{fig:fig3}
\end{figure}

An example of an unconditionally generated flow state by the learned turbulent prior is compared to a turbulent flow state sampled from a long-time trajectory in figure \ref{fig:fig2}. 
The generated sample is a realistic flow field of the turbulence, displaying appropriate ranges of length scales, filamentary structures and ranges of vorticity values. 
A more quantitative analysis is presented in figure \ref{fig:fig3}, where the enstrophy spectrum $\Omega$ and the probability density functions (PDFs) of the total kinetic energy
\begin{equation}
    E(t) \coloneq \frac{1}{2} \langle \bm{u}^2 \rangle_V,
\end{equation}
and the total dissipation rate
\begin{equation}
    D \coloneq \frac{1}{Re} \langle | \nabla\bm{u} | ^2 \rangle_V = \frac{1}{Re} \langle \omega^2 \rangle_V,
\end{equation}
are computed from 1000 unconditionally generated vorticity samples, where the average over the volume $V$ is defined as
\begin{equation}
    \langle \bullet \rangle_V \coloneq \frac{1}{(2\pi)^2} \iint \bullet  \; d^2\bm{x}.
    \label{eq:spatial_av}
\end{equation}
We normalize these statistics by the respective values of the laminar solution, $E_{lam} = Re^2 / (4k_f^4)$ and $D_{lam} = Re / (2k_f^2)$.

The enstrophy spectrum of the generated vorticity samples (green) tracks the true spectrum (dashed black) very closely, up to a high wavenumber cut-off around $k \approx 60$. 
The diffusion model overestimates the enstrophy contained in these very small spatial scales, which is a symptom of the spectral bias inherent to machine learning models. 
The peaks and distributions of the energy and dissipation PDFs are reproduced faithfully by the unconditional generation, showing that the diffusion model has learned a reasonable prior of the turbulence. 
The focus for the remainder of this paper is the dynamics-guided conditional sampling (DG-Diffusion).

\subsection{Single cluster of turbulent solutions}
\label{sec:accuracy}

\begin{figure}
    \centering
    \includegraphics[width=\linewidth]{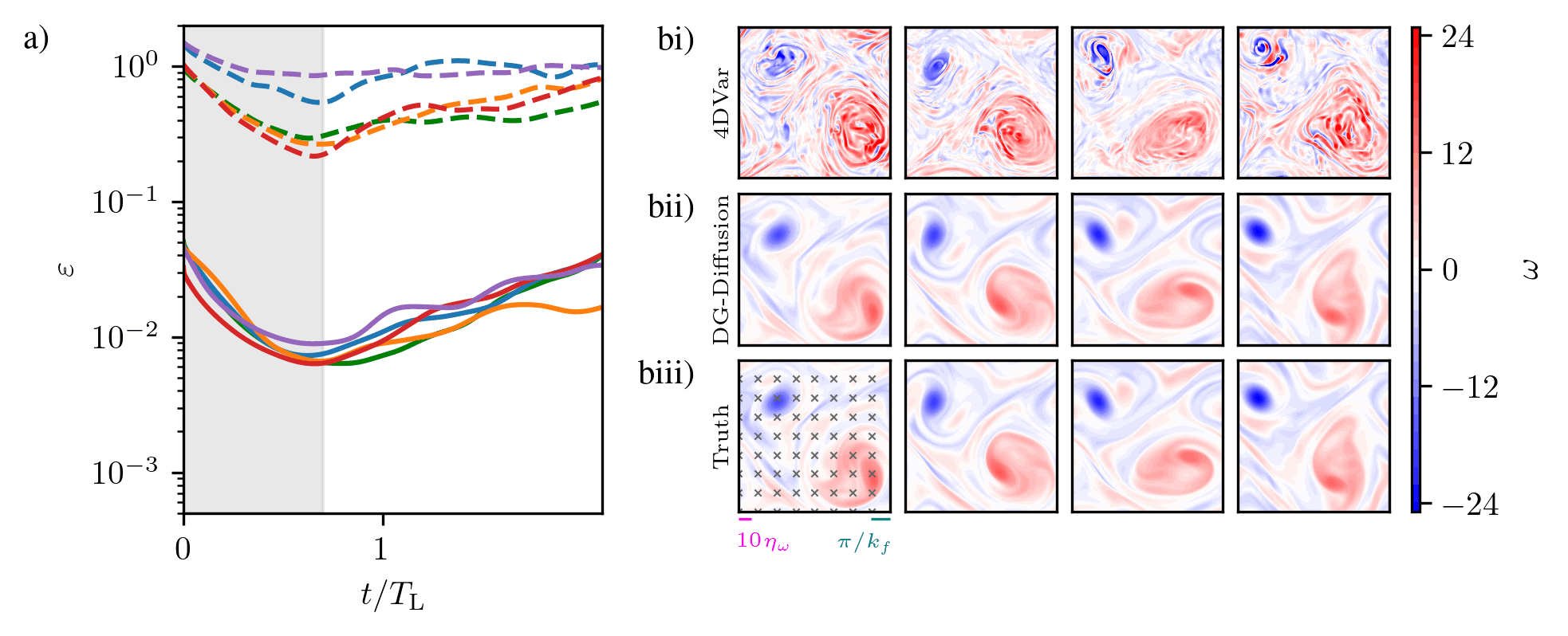}
    \caption{(a) Relative error $\varepsilon$ of the estimated turbulent field $\omega_0^*$ by (solid lines) DG-Diffusion and (dashed lines) 4DVar as a function of time normalized by the Lyapunov timescale. Five independent DA solutions are distinguished by colour. The data-assimilation time horizon $[0,T]$ is marked by the grey region. (b) The estimated $\omega_0^*$ vorticity fields for four of the five DA solutions by (bi) 4DVar and (bii) DG-Diffusion, compared to the (biii) reference initial vorticity fields $\omega_0^R$. The sensor array is shown by the crosses in the leftmost truth panel, alongside the Kraichnan and forcing length scales. The (green) fifth DA solution is presented in more detail in figure \ref{fig:fig5}.}
    \label{fig:fig4}
\end{figure}

We first consider sufficient measurements, such that DG-Diffusion identifies a single cluster of solutions.
The reference flow trajectory is observed over the time horizon $T \approx 0.7 T_L$, where the Lyapunov timescale, $T_L = 2.9$ for $Re = 400$, is computed using the method of \citet{benettin1976}.
The spatial coarsening for the observations is set such that the sensor spacing in the $x$ and $y$ directions is $\Delta x = \Delta y \approx 15\eta_\omega$.
The resulting sensor array is visualized in figure \ref{fig:fig4}biii, alongside $l_c^{2D}$ and the Kraichnan length scale $\eta_\omega$ \citep{kraichnan1967}.
The temporal coarsening is set such that observations are sampled every $\Delta t \approx 0.51 \eta_\omega /u_{rms}$.

The results are compared to adjoint variational assimilation (4DVar).  
To ensure a fair comparison, an equal $N= 500$ diffusion steps were used for DG-Diffusion to match the 500 adjoint iterates used for 4DVar.
A sweep over the hyperparameter $\lambda$ that balances the prior and likelihood score functions in \eqref{eq:reverse_practice} was performed.
A linearly increasing schedule of $\lambda_n$ from 0.5 to 5 in reverse diffusion steps was found to yield the most accurate assimilation.

The evolution of the relative error,
\begin{equation}
    \varepsilon(t) = {\| f^t(\omega^*_0) - f^t(\omega^R_0) \|}\,/\,{\| f^t(\omega^R_0) \|},
\end{equation}
is reported in figure \ref{fig:fig4}, where $\omega^*_0$ and $\omega^R_0$ are the estimated and reference turbulent fields at $t=0$.
The minimum relative error over the assimilation time horizon attained by DG-Diffusion (solid lines) is approximately two orders of magnitude smaller than 4DVar (dashed lines). 
This also marks an improvement over the current state-of-the-art smoother in forced two-dimensional turbulence, which assimilates the data in the latent space of a pre-trained autoencoder \citep{cleary2026}.
Five independent DA experiments were performed at $Re = 400$.
An ensemble of 100 samples will be presented at the end of this subsection for one of these five DA experiments (green lines), and will be shown to only contain one cluster of solutions.
The tight spread of the relative error of each DA solution (coloured lines) in figure \ref{fig:fig4} highlights the improved estimation of the dynamics-guided generative sampling over 4DVar.
Two of the five 4DVar solutions may have been trapped in suboptimal local minima in the loss landscape, resulting in the wide spread in estimation accuracy.
In contrast, the prior term in DG-Diffusion continually nudges the reverse diffusion process towards realistic samples throughout the reverse process, which appears to mitigate such trapping in local minima of the DA cost function.

Contours of the initial vorticity fields are shown in figure \ref{fig:fig4}b, for four of the five solutions.
The estimated vorticity fields by 4DVar are visibly corrupted by small-scale vorticity oscillations (figure \ref{fig:fig4}bi).
This corruption of the estimated flow fields by small-scale artefacts is a well-known challenge that plagues 4DVar \citep{wang2019discrete}, and is caused by forcing of the adjoint equations \eqref{eq:ad_both} by a sparse series of singular impulses at each measurement location and time.
These high-wavenumber artefacts are erroneous and contribute to the poor estimation by 4DVar, especially at the initial time $t = 0$.  Importantly, the solutions are not on the turbulent attractor, and only approach it during their forward Navier-Stokes evolution.
As these small-scale artefacts are dissipated by viscosity throughout the forward evolution, they are not observed strongly by the late-time sensors. 
Put differently, these artefacts are in the null space of the measurements.
We stress here that these errors are unphysical and perturb the estimate off from the attractor. 
We are instead interested in unobservable modes that are computed from the highly varying flow structures among estimates on the turbulent attractor. 
The estimated vorticity fields by DG-Diffusion are not corrupted by these unphysical errors (figure \ref{fig:fig4}bii), and resemble the reference initial flow field $\omega_0^R$ very faithfully (figure \ref{fig:fig4}biii).
The learned prior ensures that the generated estimate is a physically relevant sample from the posterior distribution of realistic vorticity fields.

\begin{figure}
    \centering
    \includegraphics[width=\linewidth]{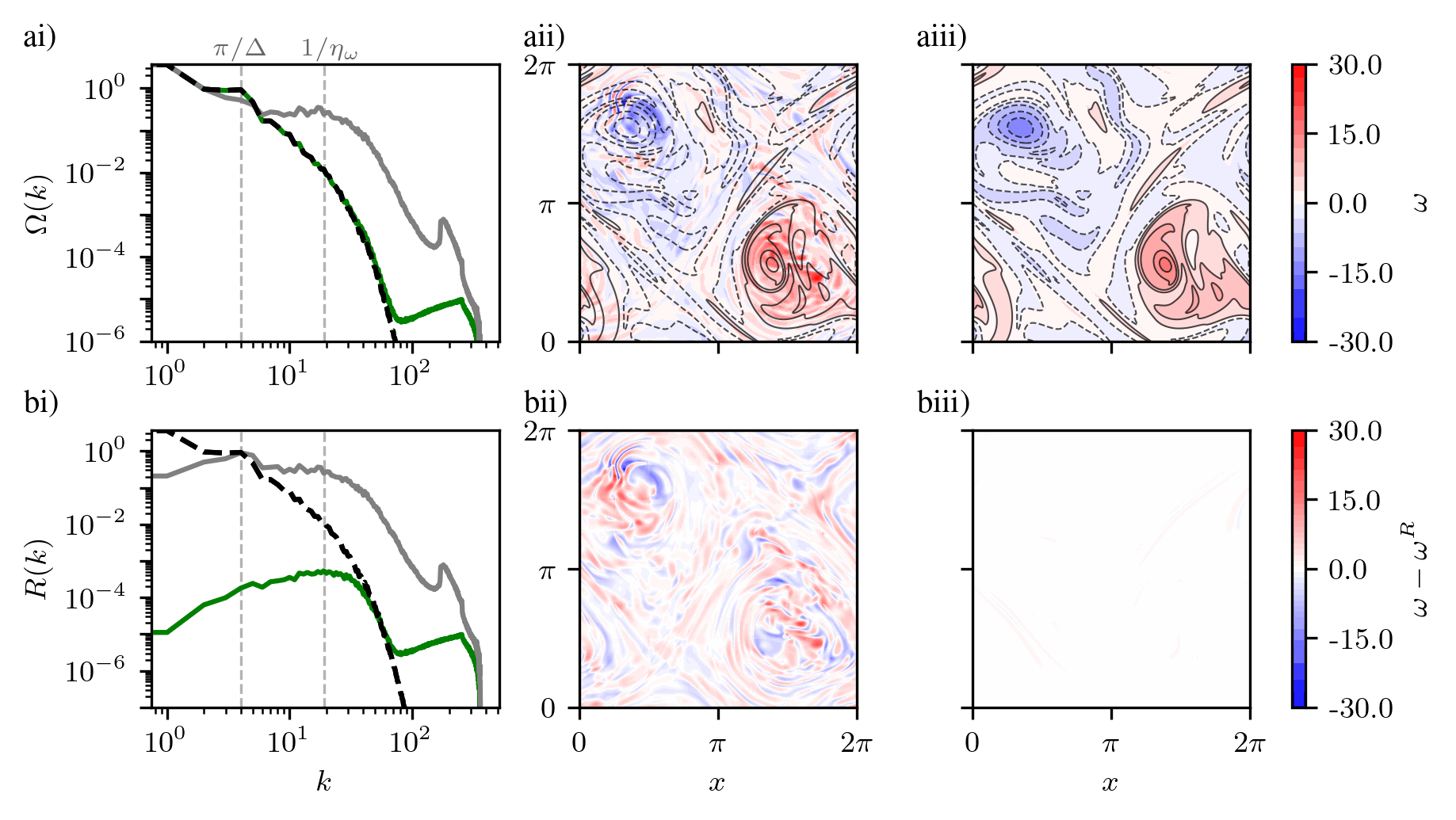}
    \caption{A comparison of the estimated initial vorticity fields $\omega^*_0$ at $Re = 400$. The left column shows (ai) the enstrophy spectrum $\Omega$ of $\omega^*_0$ and (bi) the spectrum $R(k)$ of the residual $\omega^*_0 - \omega^R_0$ from (grey) 4DVar and (green) DG-Diffusion. Filled contours of $\omega^*_0$ compared with contour lines of the reference field $\omega^R_0$ are shown in panels (aii) for 4DVar and panels (aiii) for DG-Diffusion. Filled contours of the residual $\omega^*_0 - \omega^R_0$ are shown in panels (bii) for 4DVar and panels (biii) for DG-Diffusion. }
    \label{fig:fig5}
\end{figure}

Figure \ref{fig:fig5} presents a more detailed comparison of the estimated initial vorticity field $\omega^*_0$ with 4DVar and DG-Diffusion for one of the five independent DA solutions.
The overestimation of the enstrophy in the high wavenumbers with 4DVar (grey) in panel (ai) is consistent with the unphysical small-scale artefacts.
The spectrum of the residual field $\omega^*_0 - \omega^R_0$ of the 4DVar estimate in panel (bi) shows that the unphysical errors have an appreciable share of enstrophy in scales below the Kraichnan length scale, confirming that these artefacts will be quickly dissipated by viscosity. 
These artefacts are evident when $\omega_0^*$ is compared with contour lines of $\omega_0^R$ in panel (aii), and in the visualization of the residual $\omega^*_0 - \omega^R_0$ in panel (bii).
In contrast, the enstrophy spectrum of the dynamics-guided generated flow fields (green) tracks the true spectrum very closely down to scales far below the Kraichnan scale.
The spectrum of the residual field confirms that the large scales of the DG-Diffusion estimate are captured very accurately.
This improvement in reconstruction accuracy is consistent with the very tight overlap between the contours of $\omega^*_0$ and $\omega^R_0$ in panel (aiii), and the near-zero residual field in panel (biii).
We will present a single cluster of solutions for this DA experiment at the end of this subsection, as identified from an ensemble of 100 DG-Diffusion samples.

\begin{figure}
    \centering
    \includegraphics[width=\linewidth]{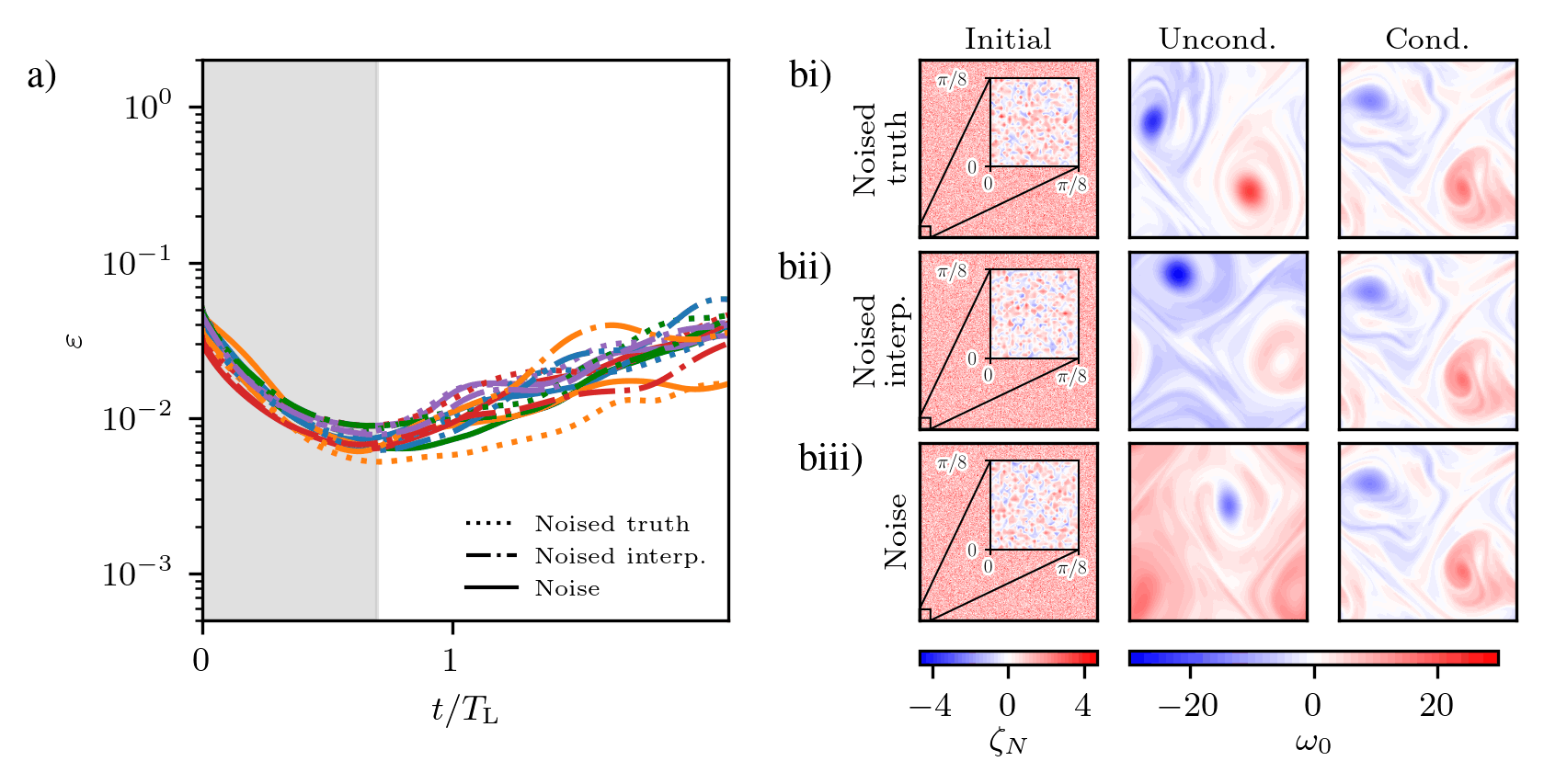}
    \caption{(a) The relative error $\varepsilon$ of the estimated vorticity field by DG-Diffusion where the initial seed $\ns_N$ is generated by (bi, dotted) noising the reference flow state $\omega_0^R$ by \eqref{eq:xn_from_x0}, (bii, dot-dashed) noising a bicubic interpolation of the initial measurements $m^R_0$ by \eqref{eq:xn_from_x0} and (biii, solid) sampling Gaussian noise $\mathcal{N}(0, I)$ as a function of time normalized by the Lyapunov timescale. Each of the five independent DA solutions are coloured according to figure \ref{fig:fig4}. The data-assimilation time horizon $[0,T]$ is marked by the grey region. (b) From left to right, the initial noisy state $\ns_N$, the unconditionally sampled vorticity field and the conditionally sampled vorticity field are visualized for each initialization approach.}
    \label{fig:fig6}
\end{figure}

An important fluid dynamical advantage of guided generative sampling is the ability to explore interpretations of the measurements on the turbulent attractor, without the need to construct ad-hoc initial guesses. 
We can sample the initial noise $\ns_N \sim \mathcal{N}(0,I)$ repeatedly, and identify non-unique solutions should they exist.
On the other hand, 4DVar is initialized by some deterministic ad-hoc approach, and the choice of this approach strongly impacts the assimilation accuracy in both two-dimensional \citep{cleary2026} and three-dimensional turbulence \citep{weyrauch2025}.

In figure \ref{fig:fig6}a, we verify that the initialization of DG-Diffusion with $\ns_N \sim \mathcal{N}(0,I)$ is adequate by considering two other approaches. 
In the first, we initialize DG-Diffusion by noising the true state (dotted line) and in the second we noise an interpolation of the measurements (dot-dashed line) using \eqref{eq:xn_from_x0}. 
The first, while impractical, can be considered as maximal information injection into the initialization, and an upper bound to the reconstruction accuracy.  
The second approach is motivated by the initialization of 4DVar, does not assume knowledge of the truth, and injects slightly more information into $\ns_N$ than the standard random draw from $\mathcal{N}(0,I)$.
We then compare the quality of these solutions to sampling the Gaussian white noise, $\ns_N \sim \mathcal{N}(0,I)$.
The overlapping trajectories of the assimilation relative error in figure \ref{fig:fig6}a highlight that DG-Diffusion does not require ad-hoc initialization approaches to achieve optimal reconstruction accuracy.
The conditionally generated $\omega^*_0$ from each initialization approach are visually indistinguishable from each other in the rightmost column in figure \ref{fig:fig6}b. 
The unconditionally generated samples in the middle column indicate the importance of the adjoint term for measurement consistency. 
Without it, the unconditional process will generate completely independent samples from the different initializations $\zeta_N$ (left column of figure \ref{fig:fig6}b) and injected noise schedule. 

\begin{figure}
    \centering
    \includegraphics[width=\linewidth]{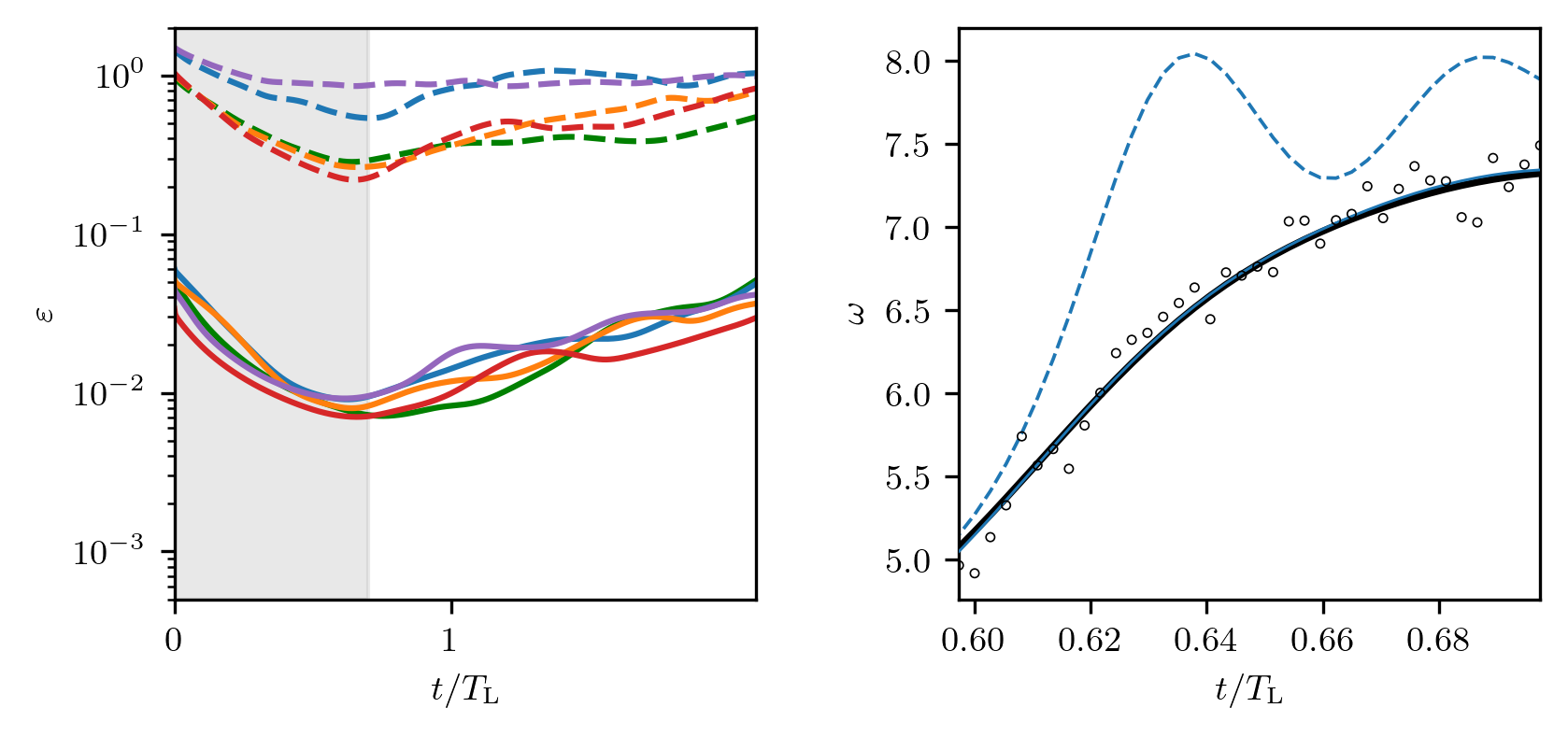}
    \caption{Robustness of DG-Diffusion to noisy measurements. (Left) The relative error $\varepsilon$ of the estimated vorticity field from noisy measurements with (solid lines) DG-Diffusion and (dashed lines) standard 4DVar as a function of time normalized by the Lyapunov timescale. Five independent DA solutions are distinguished by colour. The data-assimilation time horizon $[0,T]$ is marked by the grey region. (Right) The time evolution of the reference solution $\omega^R$ at one sensor location over the final $0.1 T_L$ of the assimilation horizon (black) compared with the estimated solutions $\omega^*$ at that sensor by (solid blue) DG-Diffusion and (dashed blue) 4DVar. The noisy measurements are indicated by empty circles. }
    \label{fig:fig7}
\end{figure}

Typically in experimental set-ups of turbulent flows, the measurements are corrupted by some sensor error.
We briefly investigate the robustness of DG-Diffusion to measurement noise.
To this end, we add Gaussian noise to the measurements of the reference trajectories
\begin{equation}
    m^R_{i,j} \gets m^R_{i,j} + \eta_{i,j},
\end{equation}
where $m^R_i = \{ m^R_{i,j} \}_{j=1}^{N_xN_y/(F_xF_y)}$ are the measurements at each discrete time $t_i$ and the Gaussian noise is distributed according to the modelling assumption $\eta_{i,j} \sim \mathcal{N}(0, \gamma^2)$.
We consider a noise amplitude of $\gamma  = 0.14$, such that the noise amplitude relative to the mean absolute measurement value is approximately $0.05$, on a similar level to previous studies \citep{wang2021state, Page_2025, cleary2026}.
The noising of one sensor over a short section of the assimilation time horizon is visualized by plotting the perturbed measurement values against the true continuous time evolution of the sensor in figure \ref{fig:fig7}.

Figure \ref{fig:fig7} shows that the reconstruction accuracy is not appreciably impacted by noisy measurements with either DG-Diffusion or 4DVar. 
This result is consistent with previous studies \citep{wang2021state, cleary2026}, which have also reported the robustness of adjoint-variational assimilation to measurement noise, in both physical state space and pre-trained latent spaces. 
The robustness to noise is a promising result in the context of tackling higher-$Re$, experimental measurements with DG-Diffusion.

\begin{figure}
    \centering
    \includegraphics[width=0.85\linewidth]{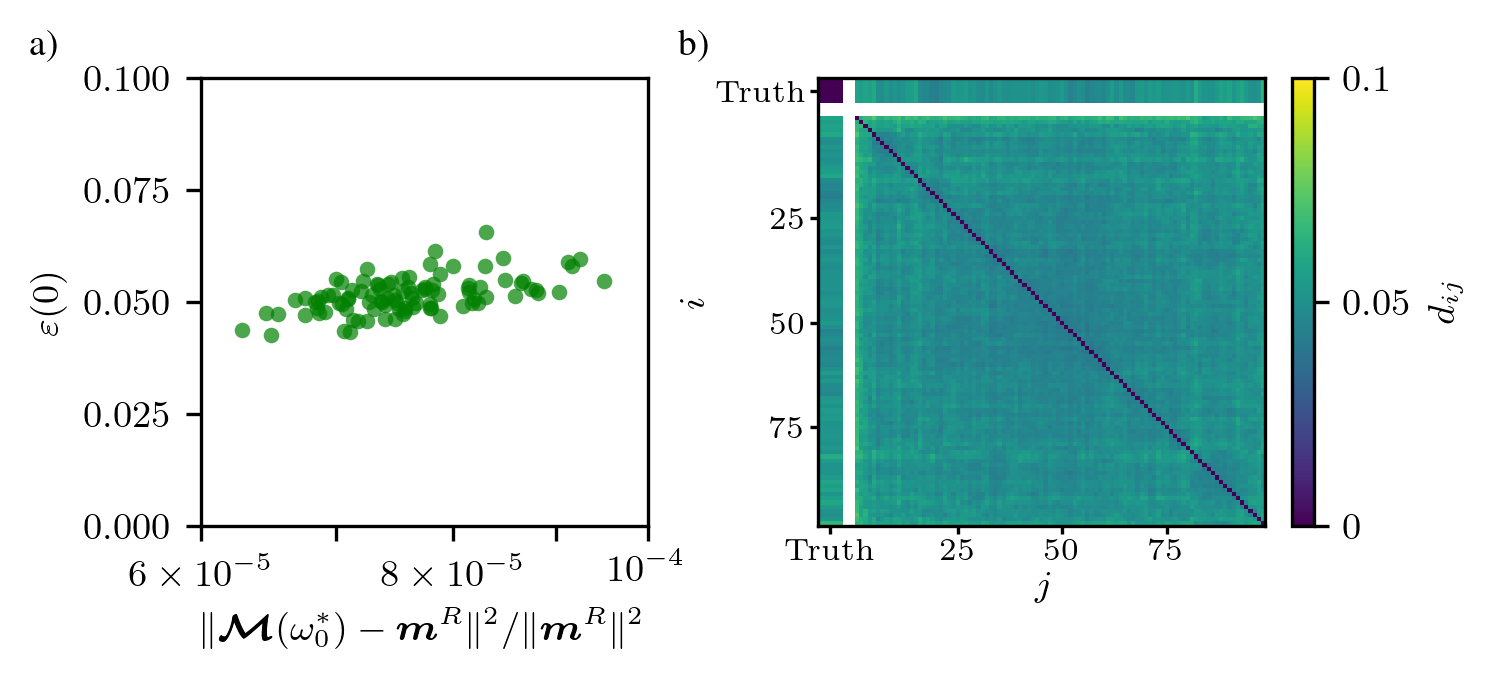}
    \caption{(a) The relative error of each generated sample at the initial time $\varepsilon(0)$ against the normalized DA measurement misfit for all the ensemble samples. (b) Normalized inter-sample distances $d_{ij}$ at the initial time. The first column/row is separated by a solid white line, and shows the normalized sample distance from the truth $\varepsilon(0)$.}
    \label{fig:fig23}
\end{figure}

We now investigate whether non-unique clusters of solutions exist.  
An ensemble of 100 flow samples, $\omega^{*i}_0$ with $i = 1,\dots, 100$, is generated for one of the five DA experiments.
The time evolution of all samples satisfies the spatio-temporal measurements very accurately.
For reference, we confirmed that the average normalized DA measurement misfit $\| \bm{\mathcal{M}}(\omega_0) - \bm{m}^R \|^2 / \| \bm{m}^R \|^2$ of an uncorrelated vorticity field sampled from the turbulent attractor is approximately equal to two, as expected. 
All the generated vorticity samples presented here are four to five orders of magnitude more consistent with the measurements, as shown in figure \ref{fig:fig23}a. 
The tight spread of the relative error of the initial vorticity fields $\varepsilon(0)$ indicates that the 100 flow samples are all clustered around the truth.
To confirm that all samples belong to a single unique cluster of solutions, we compute the distance between every pair of ensemble members, $d_{ij} = \| \omega^{*i}_0 - \omega^{*j}_0 \| / \| \omega^R_0 \|$, normalized by the magnitude of the truth, as shown in figure \ref{fig:fig23}b.
The inter-sample distances are all on the same order as $\varepsilon(0)$, confirming that a single cluster of solutions is discovered for this DA experiment.

\subsection{Unobservable modes}
\label{sec:uq}

We now identify the unobservable flow structures from the sparse measurements with DG-Diffusion, and quantify the uncertainty in the generated vorticity fields.
We characterize the posterior distribution of realistic flow states that are consistent with the measurements by computing the modes that vary the most strongly across the ensemble of vorticity samples. 
These modes correspond to the flow structures that are least observable from the spatio-temporal measurements.

\begin{figure}
    \centering
    \includegraphics[width=\linewidth]{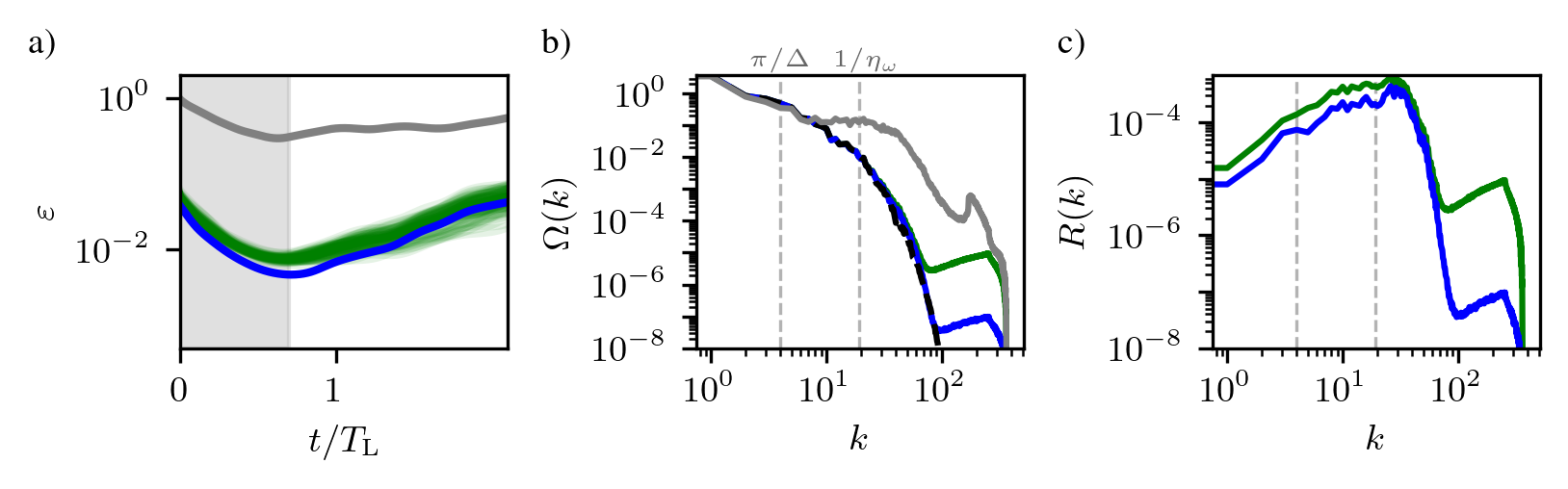}
    \caption{An ensemble of 100 samples for a single set of spatio-temporal measurements. (a) Relative error $\varepsilon$ of (green) each ensemble member $\omega^{*i}_0$, (blue) the ensemble mean $\overline{\omega}^{*}_0$ and (grey) the 4DVar estimate as a function of time normalized by the Lyapunov timescale. (b) Enstrophy spectra $\Omega$ of (green) $\omega^{*i}_0$, (blue) $\overline{\omega}^{*}_0$, (grey) the 4DVar estimate and (dashed black) the reference flow state $\omega^{R}_0$. (c) The spectra of the (blue) ensemble mean residual field $\overline{r}_0$ and (green) the residual fields of the individual ensemble members $r^i_0$. }
    \label{fig:fig8}
\end{figure}

The ensemble mean vorticity field $\overline{\omega}^{*}_0$ approximates the mean of the posterior distribution.
Figure \ref{fig:fig8}a shows that the time evolution of $\overline{\omega}^{*}_0$ (blue line) outperforms all of the individual samples from the ensemble $\omega^{*i}_0$ (green lines) over the assimilation time horizon. 
One possible interpretation of this improvement is that the averaging mitigates some of the errors along the unobservable modes which feature in the ensemble members but do not influence the measurements strongly.
The enstrophy spectrum of $\overline{\omega}^{*}_0$ is compared to the combined enstrophy spectrum of all the ensemble members $\omega^{*i}_0$ in figure \ref{fig:fig8}b.
The DG-Diffusion mean estimate is yet more realistic in the spatial scales below the Kraichnan length scale.
The reconstruction accuracy improvement spans all spatial scales, as shown by the spectrum of the residual field of the ensemble mean $\overline{r}_0 = \overline{\omega}^{*}_0 - \omega^{R}_0$ compared to the combined residual spectrum of each ensemble member $r_0^i = \omega^{*i}_0 - \omega^{R}_0$ (figure \ref{fig:fig8}c).


\begin{figure}
    \centering
    \includegraphics[width=\linewidth]{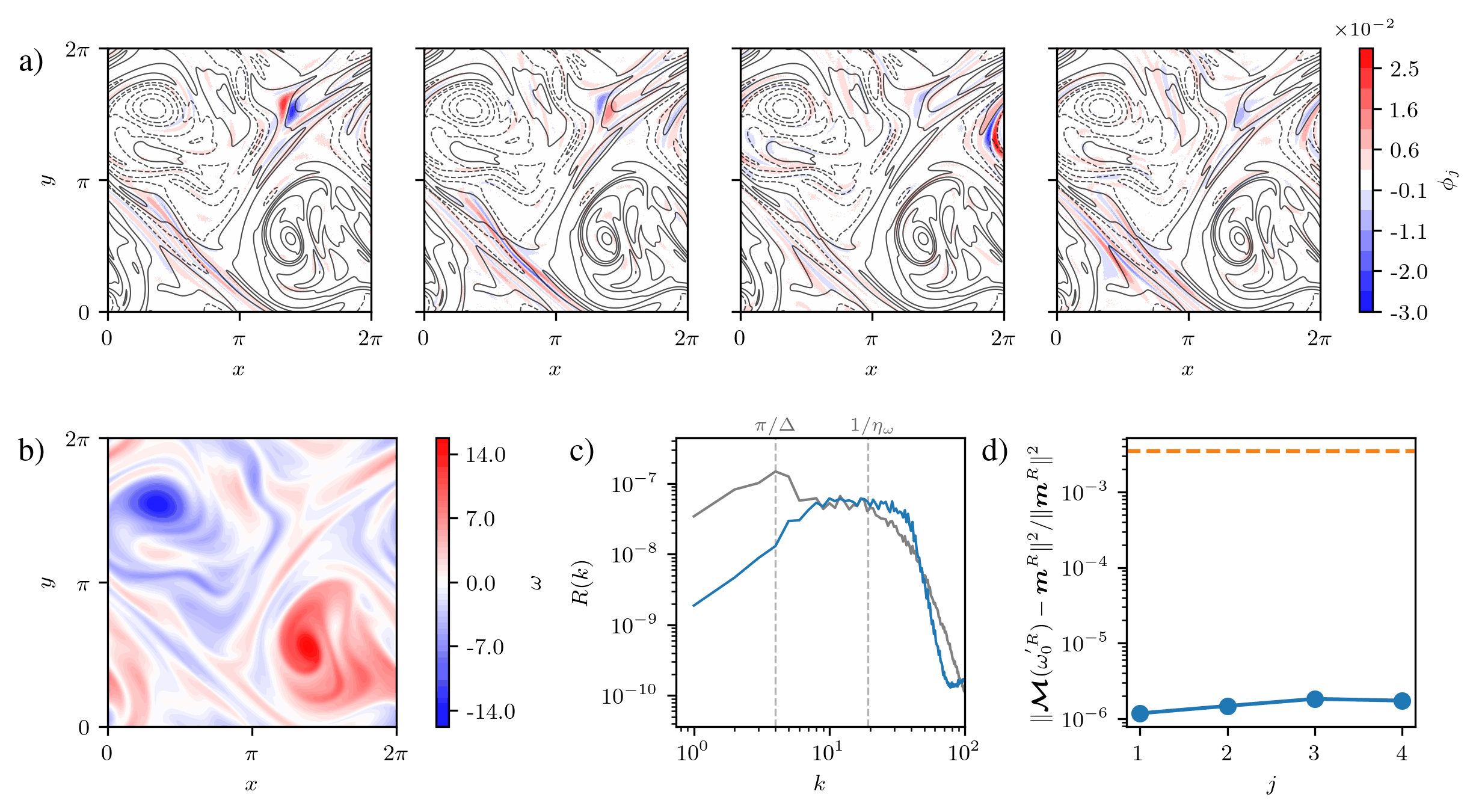}
    \caption{(a) The (filled contours) four leading unobservable modes $\phi_j$ from left to right are compared to (b, contour lines in a) the reference initial flow state $\omega^{R}_0$. (c) The spectra of (blue) all the $\phi_j$ modes and (grey) the residual of $\omega_0^*$ by 4DVar are plotted. All fields are normalized to enable comparison. (d) The normalized measurement misfit $\| \bm{\mathcal{M}}(\omega_0^{'R}) - \bm{m}^R \|^2 / \| \bm{m}^R \|^2$ due to small perturbations to the reference initial flow field $\omega'^{R}_0$ along (blue circles) $\phi_j$ and (orange dashed line) coloured-noise. }
    \label{fig:fig9}
\end{figure}

To identify the unobservable modes of this assimilation problem, we perform a principal component analysis on the ensemble members $\omega^{*i}_0$. 
The ensemble anomaly matrix 
\begin{equation}
    A = \big[\, \omega^{*i}_0 - \overline{\omega}^{*}_0 \, \big]_{i = 1,\dots,N_{ens}},
    \label{eq:ensemble_anomalies}
\end{equation}
is built from the ensemble anomalies $ \omega^{*i}_0 - \overline{\omega}^{*}_0$.
The singular value decomposition of the anomaly matrix $ A = U\Sigma V^\top $ returns the left singular vectors $U = [\phi_j]_{j=1,\dots,N_{ens}}$ and the associated singular values $\Sigma = \text{diag}(s_1, \dots, s_{N_{ens}})$.
The leading $\phi_j$ for $j = 1,\dots,4$ are shown in figure \ref{fig:fig9}a, and indicate the directions that are most difficult to estimate from the measurements.
These directions correspond to the unobservable modes from the measurements, and are compared to contours of the reference vorticity field $\omega_0^R$ (figure \ref{fig:fig9}b). 
The strongest uncertainty is detected at the border of two nearby positive vortex cores in the upper right quadrant of the flow state. 
The unobservable modes also tend to correspond to elongated vorticity structures, flagging these as difficult structures to accurately estimate from the sparse measurements.
The dominant pair of vortices appears to contain little uncertainty, indicating that these strong vorticity cores can be more easily inferred from measurements. 
A detailed analysis of whether ensemble averaging can improve the estimation of these unobservable modes is presented in appendix \ref{app:ens_avg}.

We expect that spatial scales larger than the measurement length scale should be observable. 
The spectrum of the unobservable modes (blue) exhibits significantly less energy in these larger scales, $k \le \pi / \Delta$, than the non-physical residual field of the 4DVar estimates (grey), as shown in figure \ref{fig:fig9}c.
Instead, the bulk of the unobservable enstrophy is concentrated in the scales between the measurement wavenumber $\pi / \Delta$ and $k \approx 2.5 / \eta_{\omega}$.
The band of scales with $1 \leq k\eta_\omega \leq 2.5$ is where the enstrophy cascade ends and dissipation begins to dominate. 
This range of scales is where thin vorticity filaments are formed and dissipated, and they account for ${\sim} 21\%$ of the enstrophy dissipation rate $\frac{1}{Re} \int k^2 \Omega(k)\, \mathrm{d}k $ of $\omega_0^R$.
Beyond $k \approx 2.5/\eta_\omega$, the spectrum of the unobservable modes decays more sharply than the spectrum of the 4DVar residual.
This sharper decay indicates that the unobservable modes contain less energy at these very small spatial scales that account for only 0.5\% of the enstrophy dissipation rate of $\omega_0^R$.
The lack of uncertainty at these very small scales suggests that the unobservable flow structures are dynamically relevant modes.
Moreover, as the ensemble of realistic samples is tightly clustered, the unobservable modes should approximate local directions along the attractor.


The unobservable flow structures are difficult to estimate from the measurements because perturbations in these uncertain directions have a negligible impact on the DA cost function \eqref{eq:da_cost}. 
Put differently, they have strong projections onto the null space of the measurements.
Rather than simply decaying under viscosity, the unobservable modes, viewed as an initial-time forcing, must have an inappreciable projection on the leading finite-time linear instability modes of the system, or else an amplification would be observed over this time horizon. 
We first investigate the influence of these unobservable modes on the measurements and visualize one such perturbed evolution.
We then verify the assertion that the unobservable modes are orthogonal to the leading instability modes in \S\ref{sec:amp_and_obs}.

Figure \ref{fig:fig9}d shows the deviation from the measurements when the reference flow state $\omega^{R}_0$ is slightly perturbed by these leading unobservable modes
\begin{equation}
    \omega'^{R}_0 =\omega^{R}_0 + 0.01 \times  \frac{\phi_j \| \omega^{R}_0 \|_2}{\| \phi_j \|_2}, \quad j = 1,\dots,4.
\end{equation}
The norm of this deviation is normalized by the squared $L_2$ norm of the sparse measurements $\| \bm{m}^R\|^2$, and is benchmarked by an equivalent perturbation with `coloured' noise.
The coloured noise has the same Fourier amplitudes as $\omega^R_0$, and therefore has the same enstrophy spectrum.
It is constructed in practice by assigning uniformly distributed random phases to $\mathcal{F}[\omega^{R}_0]$ that satisfy Hermitian symmetry so that the noise is real. 
The extremely small normalized values ${\sim} \mathcal{O}(10^{-6})$ when perturbing along the unobservable modes indicate the poor observability of these directions from the measurements.

\begin{figure}
    \centering
    \includegraphics[width=\linewidth]{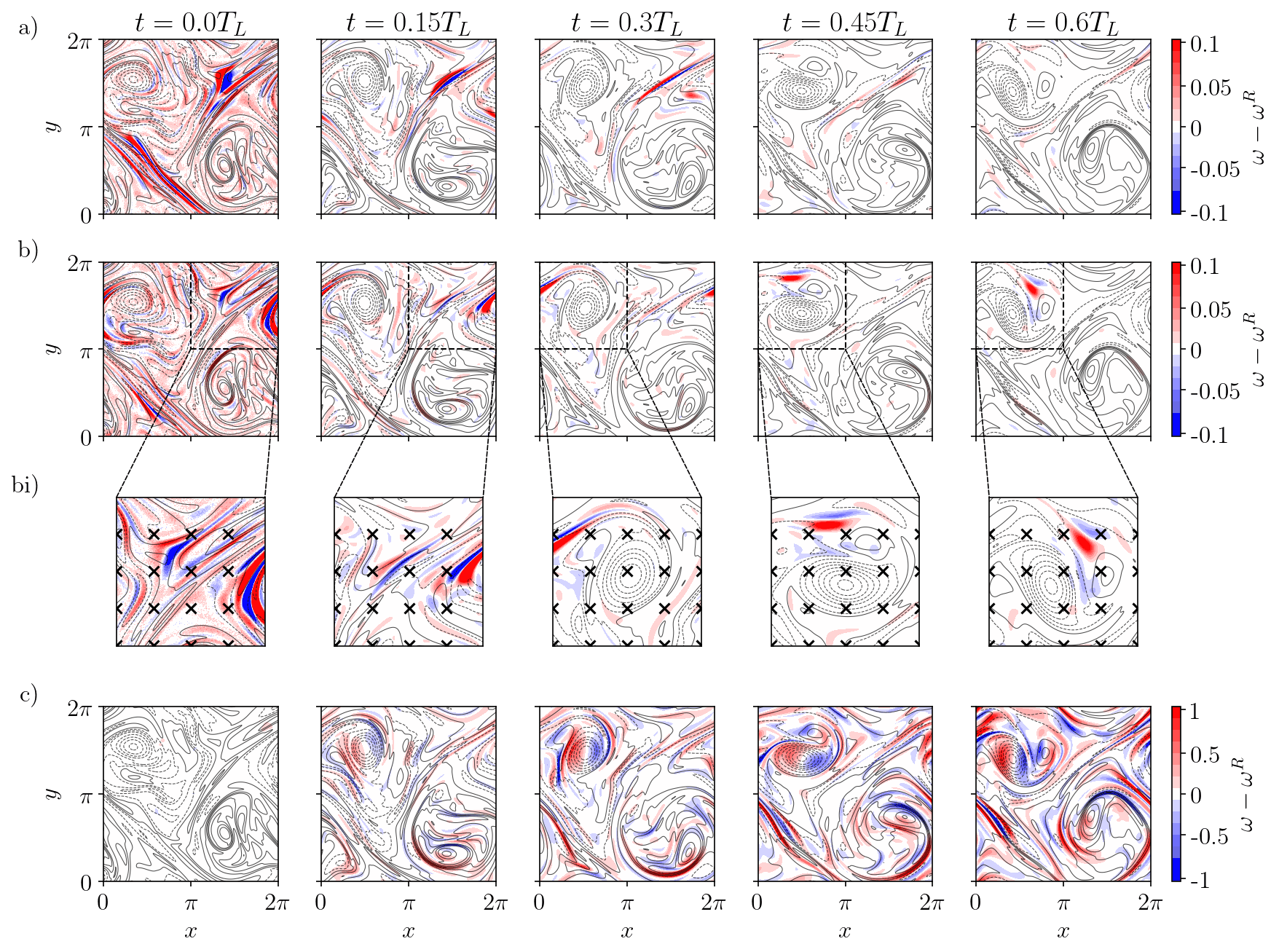}
    \caption{Snapshots of the evolution of the residual field over the assimilation time horizon from left to right, when the initial reference flow state $\omega^{R}_0$ is perturbed by (a) the leading unobservable mode $\phi_1$, (b) the unobservable mode $\phi_3$ with (bi) a zoomed view highlighting the interaction of $\phi_3$ with (black crosses) the sensors, and (c) coloured noise. Filled contours show the residual fields while line contours show the reference trajectory. Note the wider colour map range used for the noise-perturbed trajectory.}
    \label{fig:fig11}
\end{figure}

The evolution of the residual between trajectories perturbed by $\phi_1$ and $\phi_3$ and the reference trajectories $f^t(\omega'^{R}_0) - f^t(\omega^R_0)$ is shown in panels (a) and (b), respectively, in figure \ref{fig:fig11}.
Viscosity dissipates the thin vorticity filaments of modes $\phi_1$ and $\phi_3$ that overlap with the thin filaments of $\omega_0^R$, while the rounder dipole-like structure in $\phi_1$ is first drawn out into a filament and then dissipated in the same way.
The circular structure in the top right of $\phi_3$ that aligns with the edge of a dominant vortex in $\omega_0^R$ is unobservable for another reason. 
It is carried around the dominant vortex without being thinned or strongly decaying, but crucially passes between the sensors throughout the assimilation window, as highlighted by panels (bi).
In contrast, the residual field due to perturbation by the coloured noise (figure \ref{fig:fig11}c) quickly amplifies throughout the computational domain, in particular around the dominant vortex cores.
Note that the colour map used for the perturbations by the unobservable modes spans a range that is ten times smaller than the colour map used for the noise-perturbed trajectory.

\begin{figure}
    \centering
    \includegraphics[width=\linewidth]{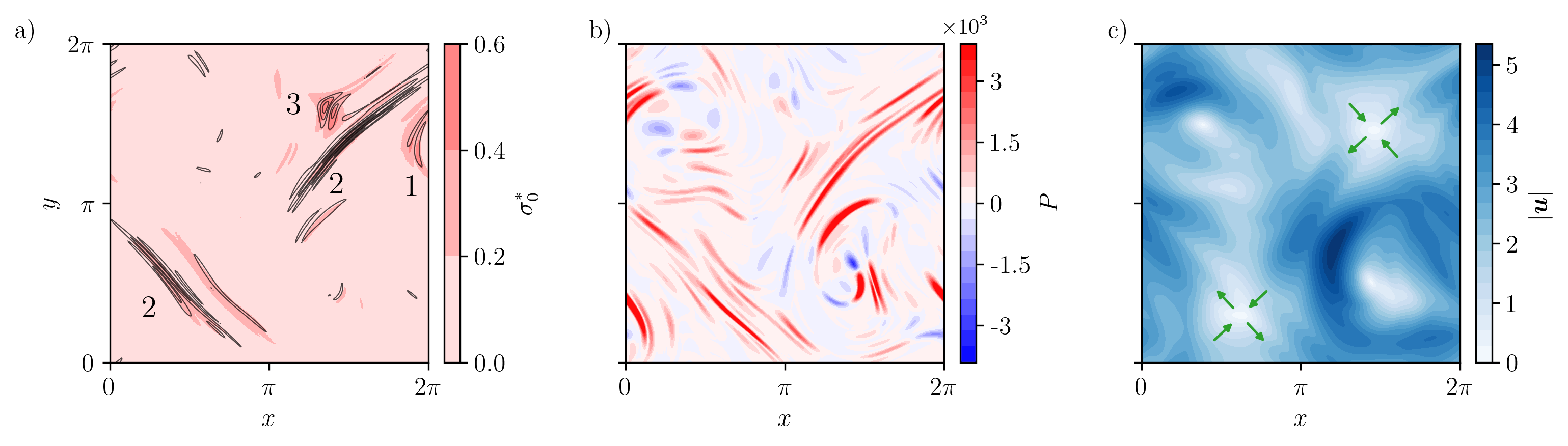}
    \caption{(a) Coloured contours show the standard deviation field of the ensemble $\sigma^*_0$, and contour lines show the absolute value of the ensemble mean residual field $|\overline{r}_0|$. (b) Coloured contours show the gradient-production field $P$ of $\omega_0^R$. (c) Coloured contours show the speed $|\bm{u}|$ of $\omega_0^R$, while the green arrows indicate extensional and compressive directions of the strain field $S_{ij}$ in low speed regions of $\omega_0^R$ away from the vortex cores.}
    \label{fig:fig12}
\end{figure}

The standard deviation of the ensemble of DA solutions, $\sigma^*_0 = \sigma^*_0(x,y)$, provides a proxy for the error in the mean estimate $|\overline{r}_0| = |\overline{\omega}^{*}_0 - \omega^{R}_0|$. 
Figure \ref{fig:fig12}a shows that the dominant structures of $|\overline{r}_0|$ are well represented by $\sigma^*_0$.
The correlation
\begin{equation}
    \mathcal{C}(\sigma^*_0, |\overline{r}_0| ) = \frac{\langle \sigma^*_0, |\overline{r}_0| \rangle}{\left\| \sigma^*_0 \right\|_2 \, \left\| \overline{r}_0 \right\|_2}
\end{equation}
of these two fields is 0.59. 
The magnitude ratio
\begin{equation}
    \mathcal{D}(\sigma^*_0, \overline{r}_0 ) = \frac{\left\| \sigma^*_0\right\|_2}{\| \overline{r}_0 \|_2}
\end{equation}
of these two fields is 0.91. 
The correlation and similar magnitudes indicate that the standard deviation of the ensemble is a good predictor of the dominant structures of the true residual field.
This accurate quantification of the uncertainty in the assimilation estimates is a favourable property of DG-Diffusion that is enabled by the ability to sample from the posterior distribution of flow states conditional on the measurements. 

In figure \ref{fig:fig12}, the region marked `1' evades the sensors in a similar fashion as discussed for the unobservable mode $\phi_3$.
To understand the two other marked spatial structures of the ensemble uncertainty from a fluid dynamical perspective, we compare $\sigma^*_0$ with two derived fields from $\omega_0^R$.
The first is the production of vorticity
gradients of $\omega_0^R$ by strain,
\begin{equation}
    P = -\partial_i\omega\, S_{ij}\, \partial_j\omega,
  \label{eq:grad_production}
\end{equation}
where $S_{ij} = \frac{1}{2}(\partial_i u_j + \partial_j u_i)$ is the strain-rate tensor.
Regions in which $P > 0$ indicate where $\nabla\omega$ is aligned with the compressive principal direction of the strain, such that vorticity gradients are being sharpened into
thin filaments.
A perturbation in these regions will be quickly thinned and dissipated, before it influences the sensors. 
Figure \ref{fig:fig12}b shows that regions of strong gradient production correlate with the regions of large uncertainty $\sigma^*_0$ marked by the number `2'.

However, regions of $P > 0$ do not account for the dominant dipole-like structure in $\phi_1$ in figure \ref{fig:fig9}a that is marked by a number `3' in figure \ref{fig:fig12}a.
Instead, this uncertain flow structure correlates with regions of slow flow speed $|\bm{u}|$ of $\omega_0^R$, as shown in figure \ref{fig:fig12}c.
There are four distinct regions where the flow is the slowest.
Two of these slow regions sit in the centre of the dominant vortex cores where rotation dominates, as shown by $Q < 0$ where $Q = 2S_{ij}S_{ij} - \omega^2$ is the Okubo-Weiss parameter \citep{okubo1970,weiss1991}. 
Strain dominates in the other two slow flow regions, such that $Q > 0$, and green arrows mark the extensional and compressive principal directions of $S_{ij}$. 
The dipole-like uncertainty structure in $\phi_1$ sits on the top right strain-dominated slow region, such that a perturbation there will be stretched in the direction marked by the outward arrows, thinned in the direction marked by the inward arrows, while not being advected to other parts of the domain. 
This is consistent with the evolution of the perturbation field by $\phi_1$ in figure \ref{fig:fig11}a.

In summary, we have identified three physical mechanisms by which flow structures in forced two-dimensional turbulence are unobservable from measurements.
The unobservable structure associated with each physical mechanism is marked by the corresponding number in figure \ref{fig:fig12}a.
The first is a non-decaying flow structure (`1') that does not influence the sensors, and explains the unobservability of the circular flow structure at the edge of a dominant vortex core in $\phi_3$.
The second mechanism explains flow structures that align with regions of strong vorticity gradient production (`2'), which underpins the thin filamentary unobservable flow structures that appear in all the leading $\phi_j$.
The third is a flow structure that sits in slow strain-dominated flow regions (`3'), such that perturbations linger in these slow regions and are quickly thinned and dissipated before they can influence the sensors.

\subsection{Instability and observability}
\label{sec:amp_and_obs}

To further understand why these particular flow structures are so unobservable from the measurements, we consider in this section the leading linear instability modes of the system and the leading observability modes of the measurements.
The leading linear instability modes are defined as the unit-norm perturbation directions to the reference flow state $\omega^{R}_0$ which excite the largest perturbation at the end of the assimilation time horizon $t = T$, to linear order. 
Following \citet{farrell1996}, we linearize the nonlinear time forward map of the system $\omega^R_T = f^T(\omega^R_0)$ about the reference trajectory, such that perturbations evolve linearly by the propagator
\begin{equation}
    \delta \omega_T = L_T \delta \omega_0,
\end{equation}
where the propagator is the Jacobian $L_T = \partial f^T / \partial \omega_0^R$.
The maximizer of the perturbation enstrophy
\begin{equation}
    \max_{\| \delta\omega_0 \| = 1} \| \delta\omega_T \| = \max_{\| \delta\omega_0 \| = 1} \| L_T\delta\omega_0 \|
\end{equation}
is the leading eigenvector $v_1$ of $L_T^{\top}L_T$, or equivalently, the leading right singular vector of $L_T$. 
Thus, the leading orthonormal linear instability modes of the reference state $\omega^R_0$ over the assimilation time horizon are the leading right singular vectors $v_j$ of the propagator.

The observability modes are defined as the leading eigenvectors of the observability Gramian \citep{rowley2005model}, or Hessian of the DA cost function at optimality
\begin{equation}
    \mathcal H =\frac{\mathscr D^2 \mathcal J}{\mathscr D \omega_0 \mathscr D \omega_0} \bigg |_{\omega_0 = \omega_0^R} \, .
\end{equation}
An analytic expression for this Hessian was derived by \citet{cleary2026} for two-dimensional turbulence.
The leading eigenvectors $o_j$ are the principal directions of local curvature at optimality, such that perturbations in these directions result in the largest increases in the DA cost function. 
These directions should be contrasted with the leading unobservable modes $\phi_j$, which live approximately in the null space of the measurements. 

\begin{figure}
    \centering
    \includegraphics[width=\linewidth]{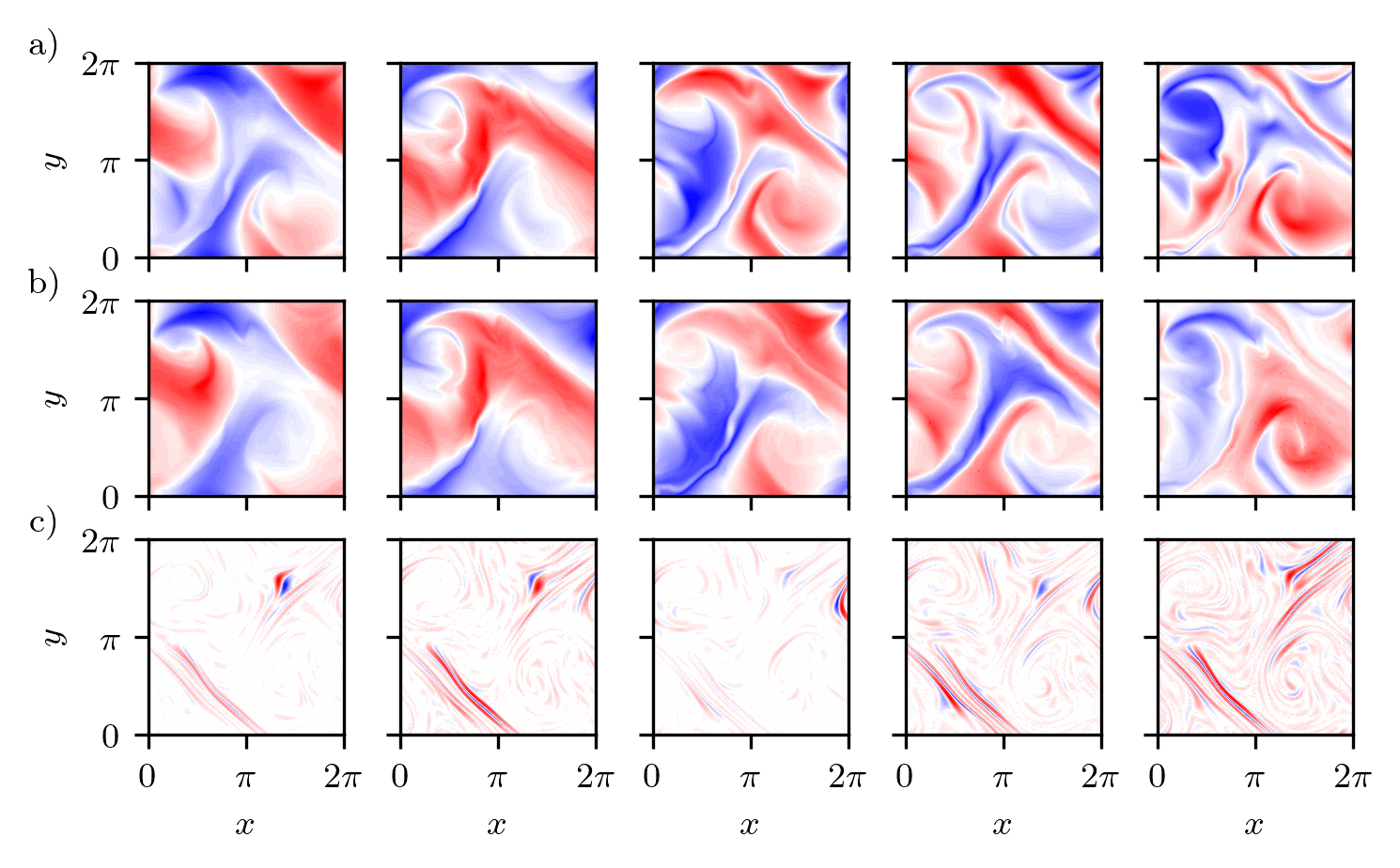}
    \caption{Shown from left to right are the five leading (a) linear instability modes $v_j$, (b) observability modes $o_j$ and (c) unobservable modes $\phi_j$.}
    \label{fig:fig13}
\end{figure}

The linear instability modes $v_j$, observability modes $o_j$ and unobservable modes $\phi_j$ for the ensemble assimilation problem from \S\ref{sec:uq} are shown in panels (a-c) of figure \ref{fig:fig13}, respectively.
Each linear instability mode is highly correlated with the corresponding observability mode, as naturally the perturbation directions that are most linearly unstable will result in the strongest impact on the DA cost function.
For reference, the correlations between each pair of leading observability and instability modes are $\mathcal{C}(o_j, v_j) = \{0.8, 0.89, 0.78, 0.81, 0.49\}$, for $j$ from one to five, respectively.
We should stress here that the $v_j$ depend on the system and the reference initial condition $\omega_0^R$, while the $o_j$ also depend on the sensor placement and spatio-temporal resolution of the measurements. 
Projections of $\omega_0^R$ onto a basis spanned by the leading five $v_j$ and a basis spanned by the leading five $o_j$ modes contain 35\% and 25\%, respectively, of the total enstrophy of $\omega_0^R$.
The unobservable modes exhibit a qualitatively different structure from both $v_j$ and $o_j$, with the majority of their energy concentrated in long, filamentary streaks as seen before.
A comparison of panels (c) to panels (a) and (b) reveals that the long filamentary structures in the unobservable modes are orientated orthogonally to strong streaky structures in the instability and observability modes.

\begin{figure}
    \centering
    \includegraphics[width=\linewidth]{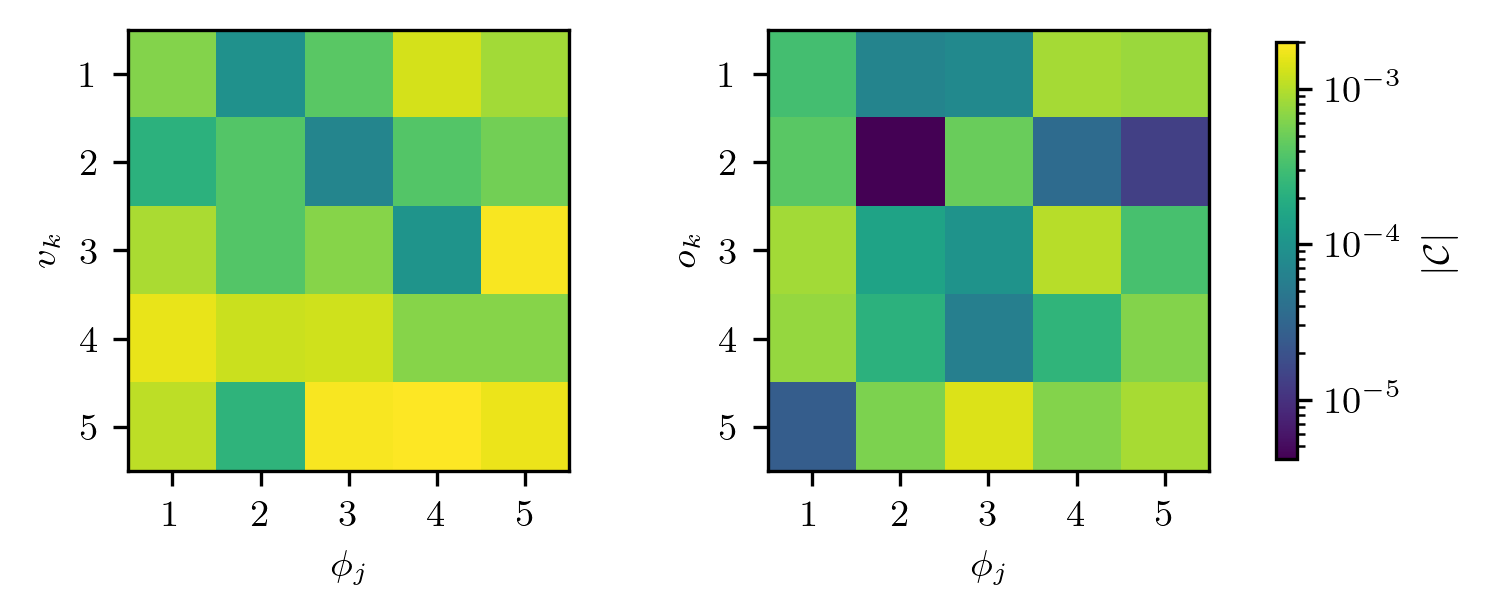}
    \caption{The absolute value of the correlation $|\mathcal{C}|$ of the five leading unobservable modes $\phi_j$ with the (left) leading five linear instability modes $v_k$ and (right) leading five observability modes $o_k$. }
    \label{fig:fig14}
\end{figure}

Each $\phi_j$ is effectively orthogonal to each $v_k$ and each $o_k$, as confirmed in figure \ref{fig:fig14}.
As such, these unobservable modes do not excite large perturbation amplitudes under the governing dynamical equations, and they are orthogonal to the modes that most strongly influence the sensors.
The magnitudes of these correlations should be compared to the magnitudes of the correlations of $\omega_0^R$ with $v_j$ and $o_j$, which both span ranges approximately three orders of magnitude larger, between 0.014-0.521.
The magnitudes of the correlations of $v_j$ and $o_j$ with truth-coloured noise span a similar range of 0.08-0.438.  
The orthogonality to leading instability and observability modes is another perspective on the unobservability of the $\phi_j$ modes, in addition to the three physical mechanisms identified in \S\ref{sec:uq}.

\subsection{Non-unique solutions}
\label{sec:nonunique}

An often cited limitation of data assimilation in turbulence is the non-uniqueness of solutions that are consistent with a sparse set of turbulent flow measurements. 
These non-unique solutions may appear as alternative minima in the cost landscape of the data-assimilation problem. 
We wish to distinguish two classes of local minima.
The first is associated with initial conditions that belong to the turbulent attractor that locally minimize the cost by approximating the measurements.
The second class includes initial conditions that do not belong to the attractor, but still provide a locally optimal approximation of the measurements.
This second class of initial conditions then subsequently evolve onto the attractor due to the forward evolution under the Navier-Stokes equations.
As visualized by the schematic in figure \ref{fig:fig0}, the estimated turbulent fields by 4DVar in \S\ref{sec:accuracy} that are corrupted by non-physical small-scale velocity oscillations may be considered as examples of such unrealistic local minima.
In contrast, we are searching for the first class of local minima, which correspond to the set of non-unique solutions that satisfy the spatio-temporal measurements.

As we can generate ensembles of realistic samples from the turbulent attractor that are consistent with time series of measurements, we can search for examples of such non-unique solutions.
Given that all solutions in \S\S\ref{sec:accuracy}--\ref{sec:uq} were clustered tightly around the truth, in this section we consider a sparser measurement configuration as summarized in table \ref{tab:tab1}. 
The sensor spacing in the $y$ direction is now set to $\Delta y \approx 30\eta_\omega$.
We also coarsen more aggressively in time than before by a factor of 16, such that $M = 1024$ and $\Delta t \approx 8.2 \eta_\omega/u_{rms}$.
The data assimilation time horizon is halved to $T \approx 0.35 T_L$ and the sensor lattice is shifted by 32 grid points in the $y$-direction.

\begin{figure}
    \centering
    \includegraphics[width=\linewidth]{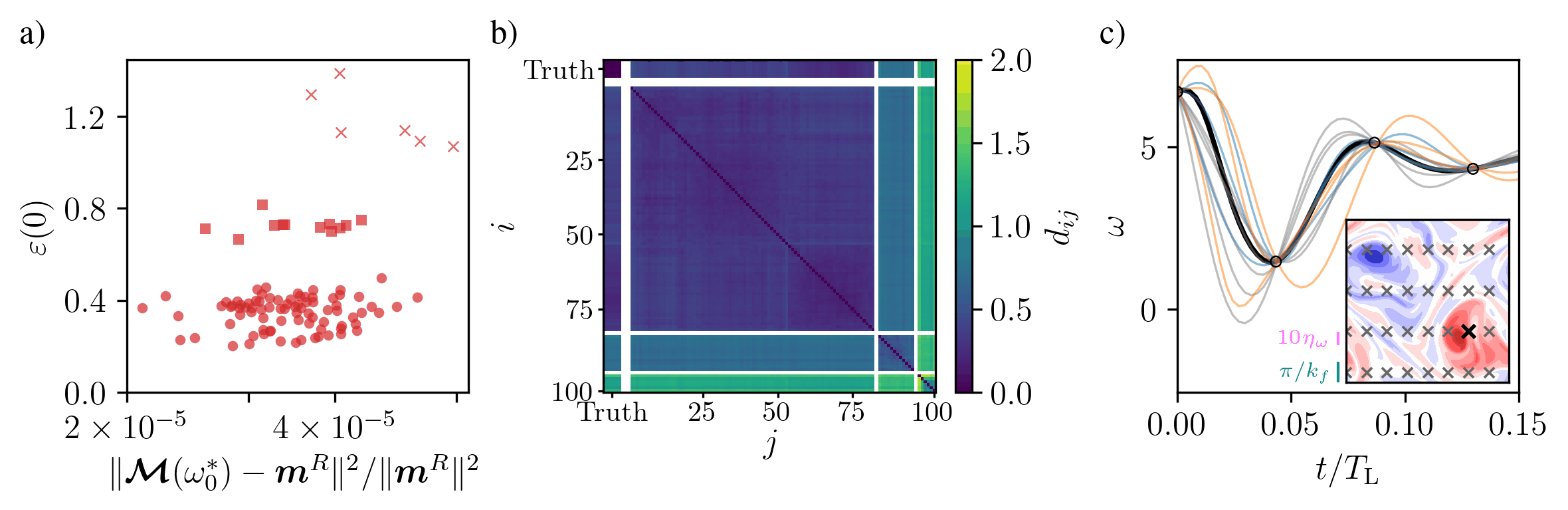}
    \caption{(a) The relative error of each generated sample at the initial time $\varepsilon(0)$ against the normalized DA measurement misfit for the sparser sensor configuration. The truth cluster is indicated by circles, the alternative cluster by squares and the unclustered samples are indicated by crosses. (b) Normalized inter-sample distances $d_{ij}$ at the initial time. White lines separate clusters and the first column/row shows the normalized sample distance from the truth $\varepsilon(0)$. (c) The time evolution of (black) the reference solution $\omega^R$ at one sensor location compared with representative samples from (blue) the truth cluster, (orange) the alternative cluster and (grey) the unclustered samples. Measurement times indicated by empty circles. This sensor location is specified by the black sensor on the initial $\omega^R_0$ in the inset, alongside the Kraichnan and forcing length scales.}
    \label{fig:fig20}
\end{figure}

An ensemble of 100 DA solutions using DG-Diffusion was generated, within which we identify different clusters of non-unique solutions. 
Figure \ref{fig:fig20}a shows that all generated initial-vorticity samples reproduce the measurements very faithfully.
As before, all the generated vorticity samples presented here are five orders of magnitude more consistent with the measurements than an uncorrelated vorticity field sampled from the turbulent attractor. 
Despite the accuracy of the DA solution, there is a wide spread in $\varepsilon(0)$, the relative error between the estimated initial vorticity and the truth.

We extract clusters from the ensemble of solutions by similarity between the initial vorticity fields, using complete-linkage hierarchical clustering.
We first compute the distance between every pair of ensemble members, $d_{ij} = \| \omega^{*i}_0 - \omega^{*j}_0 \| / \| \omega^R_0 \|$, normalized by the magnitude of the truth, as shown in figure \ref{fig:fig20}b. 
Each member starts in its own cluster, and the two clusters whose furthest pair of members is closest are repeatedly merged, until any further merge would place two members with $d_{ij} > 0.7$ in the same cluster. 
As such, every pair of members within a cluster are at most $d_{ij} = 0.7$ apart. 
While the cluster diameter is large, we found $d_{ij} = 0.7$ to be the best value that distinguishes the truth cluster from the remaining non-unique solutions in the ensemble.
Clusters with fewer than five members are discarded, and their members are considered unclustered.
A cluster whose members all lie within $0.7$ of the truth is identified as the `truth cluster'.

The truth cluster is indicated by the red circle markers in panel (a), while there exists a second cluster further from the truth that is indicated by the square markers.
The small intra-cluster values of $d_{ij}$ in panel (b) indicate that these are two genuine clusters of solutions, corresponding to two separate maxima in the posterior distribution of flow states consistent with the measurements. 
The remaining vorticity samples that could not be clustered by the simple hierarchical algorithm are marked by the red crosses in panel (a), and their corresponding values of $d_{ij}$ are $\mathcal{O}(1)$ across the entire ensemble in panel (b).

The evolution of vorticity at one sensor location of representative samples from each cluster is shown in figure \ref{fig:fig20}c.
The samples in the truth cluster (blue) track the reference solution closely throughout time, while the other non-unique samples diverge from the truth in between measurement times.
Nonetheless, all the samples are consistent with the measurements, as shown by the convergence of the curves at the measurement times. 
The inset indicates the spatial configuration of the sensors, emphasizing that the resolution in the $y$ direction is now coarser than the synchronization length scale in two-dimensional turbulence.  

\begin{figure}
    \centering
    \includegraphics[width=\linewidth]{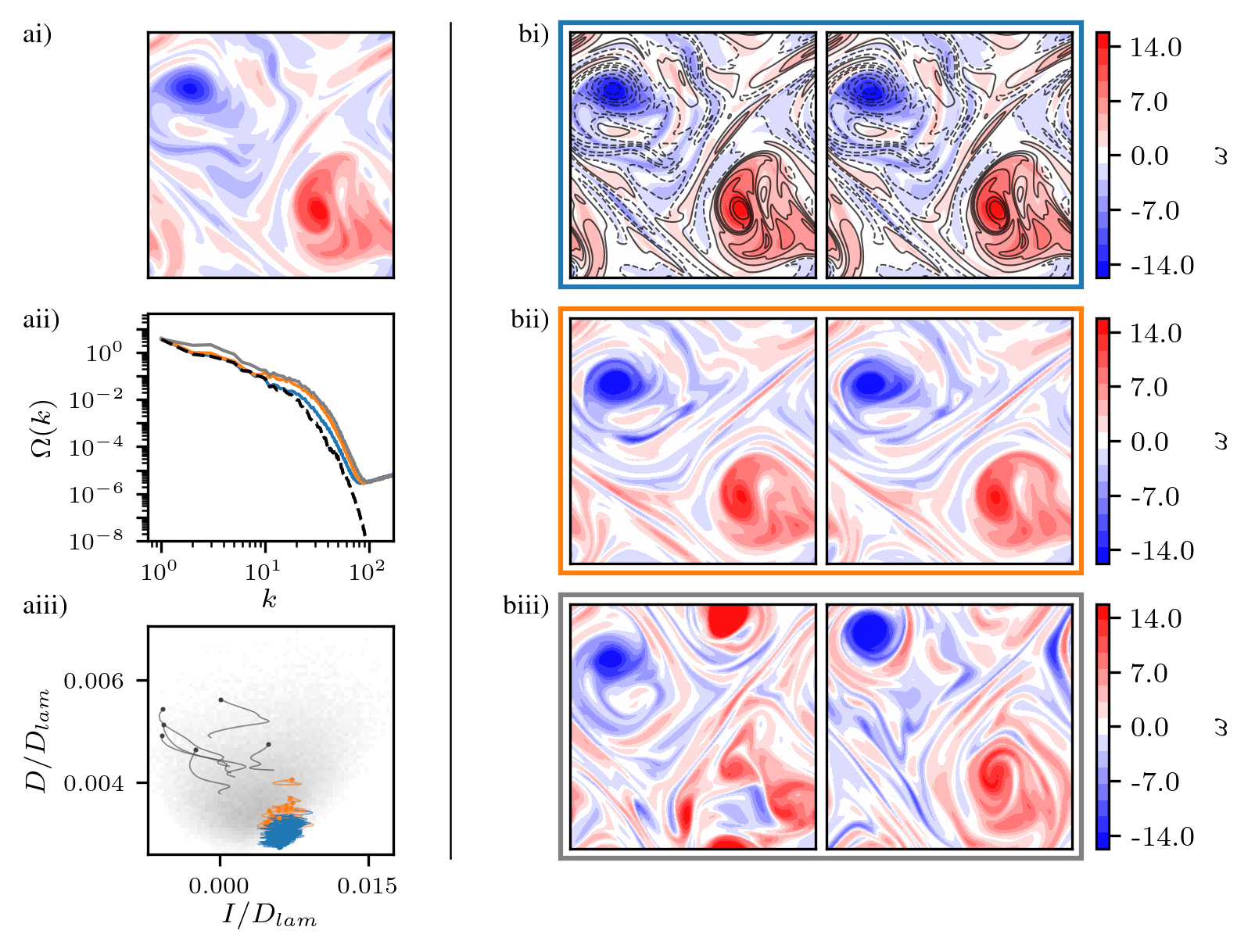}
    \caption{Non-unique solutions for the coarser sensor configuration. (ai) Out-of-plane vorticity contours of the true snapshot, (aii) the enstrophy spectrum of the truth cluster (blue), the alternative cluster (orange), unclustered samples (grey) and the truth (black, dashed), and (aiii) the normalized dissipation $D / D_{lam}$ against the normalized production $I / D_{lam}$ of each (dots) non-unique sampled initial condition and (solid lines) its subsequent time evolution, coloured by its cluster. The light grey background indicates the two-dimensional probability density function of the turbulent attractor. (bi-iii) Vorticity contours of representative samples from each cluster and from the set of unclustered samples, as indicated by the correspondingly coloured bounding boxes.}
    \label{fig:fig21}
\end{figure}

Figure \ref{fig:fig21} visualizes the non-unique solutions under this sparse lattice of sensors. 
Two representative vorticity samples belonging to the truth cluster are shown in the blue bounding box (figure \ref{fig:fig21}bi).
Contour lines of the truth are overlaid on these vorticity samples, which show that they accurately capture the dominant vorticity structures of the truth.
The reconstruction of the truth by members of this cluster is not as accurate as the reconstructions presented in \S\S\ref{sec:accuracy}--\ref{sec:uq}, due to the relative sparsity of the measurements.
The increase in reconstruction error is primarily concentrated in the high spatial wavenumbers as shown by the enstrophy spectrum of the truth cluster (blue) in figure \ref{fig:fig21}aii. 
In effect, the spatially sparser measurements do not sufficiently constrain these smaller vorticity structures. 

Two representative vorticity fields from the alternative cluster are shown in the orange bounding box (figure \ref{fig:fig21}bii).
The dominant vortex cores of this cluster are still broadly representative of the reference state, which is confirmed by its accurate enstrophy spectrum at the large spatial scales. 
The distinguishing features of this cluster relative to the truth cluster are concentrated in the small spatial scales, with sharper filamentary structures between the dominant cores.
The dissipation rate $D$ of the solutions in this cluster is also slightly larger than that of the truth cluster, as shown in figure \ref{fig:fig21}aiii.
Nonetheless, both $D$ and the production rate $I = \langle u \sin(k_fy) \rangle_V$ of this cluster are consistent with the turbulent attractor, demonstrating that this cluster is still a realistic flow state of two-dimensional turbulence, and a valid non-unique solution to the DA problem. 

The set of unclustered vorticity fields represents a wide range of non-unique solutions, of which two are visualized in the grey bounding box (figure \ref{fig:fig21}biii). 
These solutions contain a diverse variety of structures, from co-rotating vortex pairs to strong vorticity rings, and exhibit large dissipation rates consistent with the extreme intermittent events of the turbulent attractor. 
Four of the unclustered initial-vorticity samples lie near the edge of the turbulent attractor in the dissipation-production projection in panel (aiii), and their subsequent evolutions all tend back towards the bulk of the attractor.
All of the unclustered vorticity fields bear minimal resemblance to the reference vorticity state $\omega_0^R$ even at the large spatial scales, as evidenced by their large values of $\varepsilon(0) \sim \mathcal{O}(1)$ and their enstrophy spectrum at low wavenumbers. 
As such, the unclustered flow states are the most striking set of realistic, non-unique solutions to the DA problem under this sparser measurement configuration.
These results are the first direct evidence of non-unique solutions to a turbulent data assimilation problem from sparse spatio-temporal observations.

\subsection{Dynamical correction of a poor prior}
\label{sec:poor_prior}


As we have shown in \S\ref{sec:accuracy}, a learned prior of the turbulent flow improves the reconstruction by restricting the estimate to the manifold of physically plausible turbulent flow states. 
However, an important question is whether this prior must itself be highly accurate to ensure this improved state estimation. 
In particular, the conditional reverse process combines the learned prior score function with information supplied by the observations and the governing equations through the adjoint likelihood gradient. 
It is therefore possible that the latter can compensate, at least over the largest scales, for deficiencies in the prior.

\begin{figure}
    \centering
    \includegraphics[width=\linewidth]{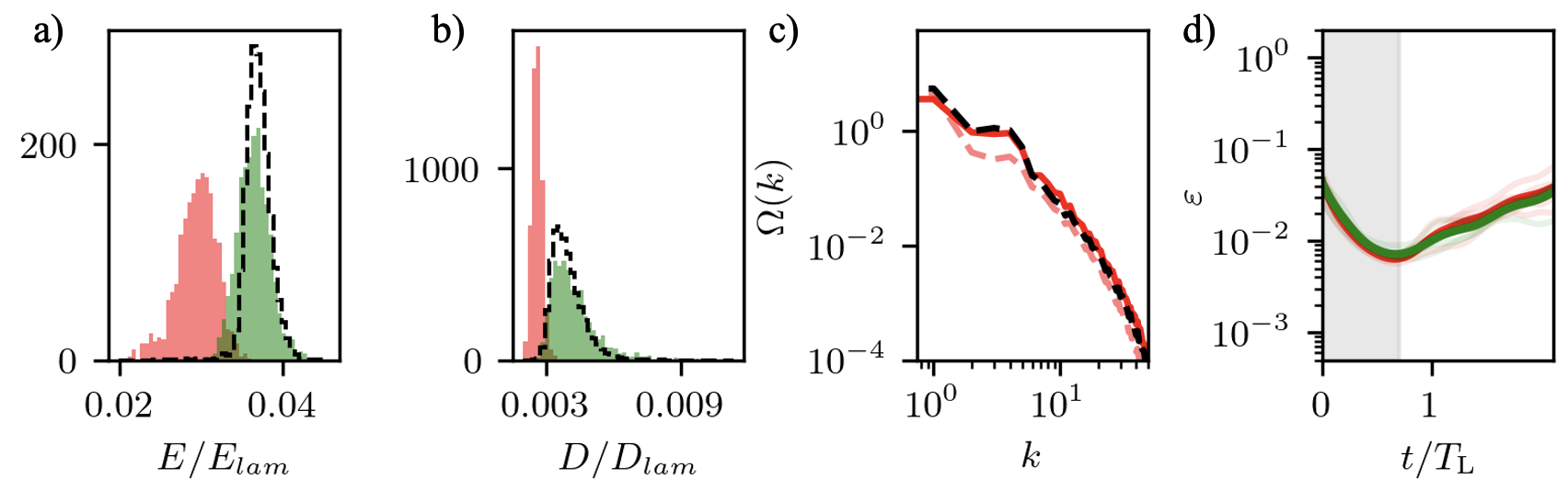}
    \caption{Comparison of the (green) good and (red) poor prior. The probability density functions of (a) kinetic energy $E$ and (b) dissipation $D$ normalized by their respective laminar values are shown. 
    (c) The enstrophy spectra $\Omega$ of (dashed) the unconditional vorticity samples, (solid) the conditional vorticity samples and (dashed black) the reference initial vorticity fields $\omega_0^R$.
    (d) The relative error $\varepsilon$ of the (faded lines) estimated vorticity fields for five independent DA experiments and (bold lines) the mean of these relative errors by DG-Diffusion as a function of time normalized by the Lyapunov timescale. }
    \label{fig:fig15}
\end{figure}


To answer this question, we construct a deliberately poor prior by training a diffusion model on unstandardized vorticity fields. 
Otherwise, all hyperparameters from appendix \ref{app:network} are unchanged.
Without standardization, the prescribed noising schedule is insufficient to map the training distribution close to the assumed terminal Gaussian distribution $\mathcal{N}(0,I)$ at $n=N$ in the forward process \eqref{eq:xn_from_x0}. 
Relative to the standardized model used throughout the preceding sections, this procedure produces noticeably degraded unconditional vorticity samples. 
Figures \ref{fig:fig15}a and \ref{fig:fig15}b show that the poor prior (red distributions) does not reproduce the PDFs of the kinetic energy and dissipation rate. 
Both quantities are biased towards lower values than the numerically simulated turbulent flow data (dashed black lines) and the unconditional vorticity samples generated by the good prior model (green distributions). 
Likewise, the unconditional enstrophy from the poor prior (dashed red line) underestimates the enstrophy content over the large spatial scales (figure \ref{fig:fig15}c). 
These discrepancies demonstrate that this poor prior does not provide an accurate representation of the large scales of the turbulent attractor, as intended.


Despite this poor characterization of the large scales of the turbulent attractor, conditional sampling on the measurements produces estimates that are almost indistinguishable in accuracy from those obtained with the good prior.
The schedule for $\lambda_n$ was set to increase exponentially from 1 to 20 over the same $N = 500$ reverse diffusion steps for the poor learned prior model. 
The relative errors of the forward evolutions in figure \ref{fig:fig15}d of the conditional sampling by the good and poor prior remain close throughout the two Lyapunov time units shown. 
Moreover, the enstrophy spectrum of the conditional vorticity samples obtained with the poor prior (solid red line) is improved over the unconditionally generated enstrophy spectrum, and closely follows the reference spectrum. 
These results demonstrate that the Navier-Stokes-guided reverse process is capable of injecting information from the measurements and governing equation constraints to satisfy the observations, which results in more realistic flow samples.

\begin{figure}
    \centering
    \includegraphics[width=\linewidth]{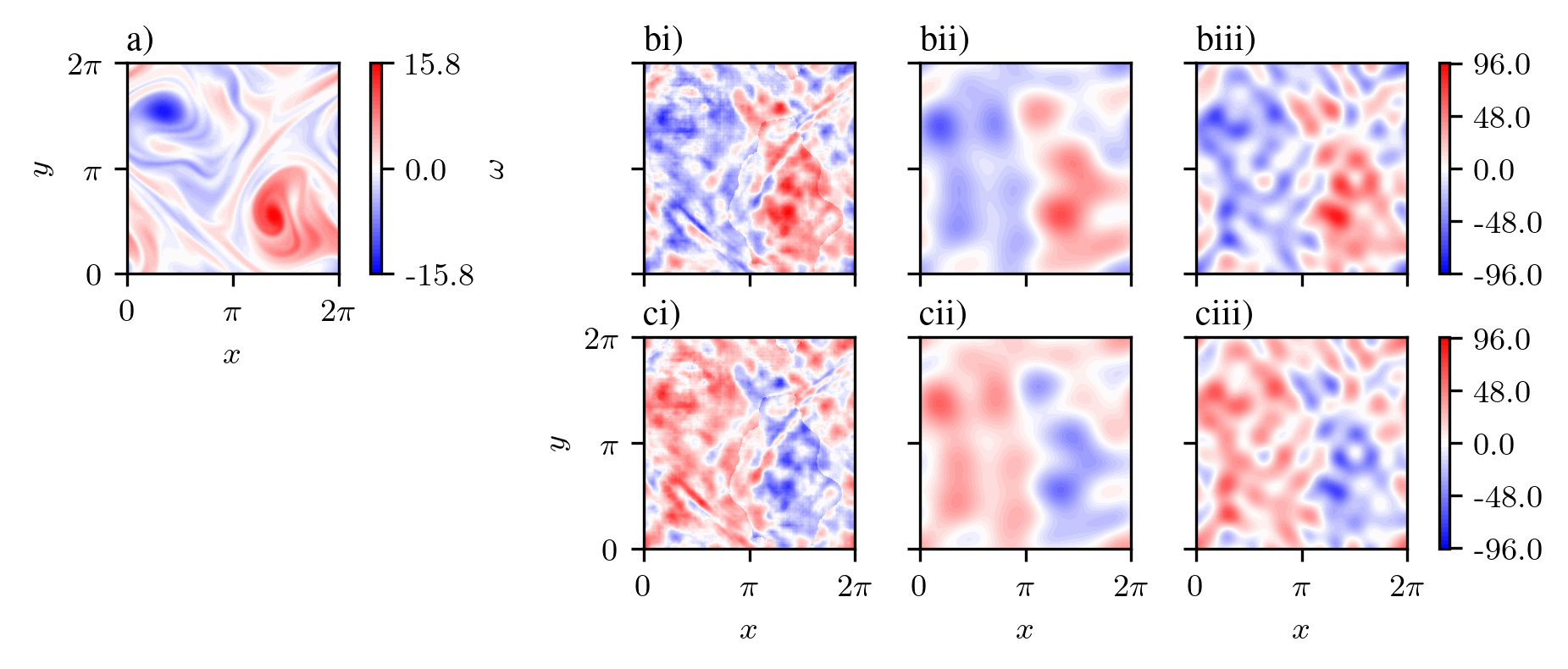}
    \caption{(a) The reference initial state $\omega_0^R$. The total cumulative (b) adjoint contribution $\mathcal{A}_{0}$ and (c) generative contribution $\mathcal{G}_{0}$ to the sampled vorticity field using the good prior, as defined in \eqref{eq:cumulative_contributions}. Column (i) shows the unfiltered contributions, while columns (ii) and (iii) show the contributions after filtering to retain wavenumbers $k\leq4$ and $k\leq8$, respectively.}
    \label{fig:fig16}
\end{figure}

To identify how this correction occurs, it is useful to separate the reverse process into the cumulative generative and adjoint contributions to the vorticity field. 
Assuming that the score $s_n$ and approximate likelihood score $\hat{\tilde{g}}_n$ have been evaluated along a sampling trajectory, recursive application of \eqref{eq:reverse_practice} gives
\begin{equation}
\begin{split}
    \ns_{n} = 
    &\underbrace{\ns_N \prod_{j=n+1}^{N} \frac{1}{\sqrt{\alpha_{j}}}
    +
    \sum_{i=n+1}^{N} \left( \prod_{j=n+1}^{i} \frac{1}{\sqrt{\alpha_{j}}} \right) \beta_{i} s_{i}
    +
    \sum_{i=n+1}^{N} \left( \prod_{j=n+1}^{i-1} \frac{1}{\sqrt{\alpha_{j}}} \right) \sigma_{i}\epsilon_{i}}_{\mathcal{G}_{n}\,:\,\text{generative contribution}} \\
    &\underbrace{-\sum_{i=n+1}^{N} \left( \prod_{j=n+1}^{i} \frac{1}{\sqrt{\alpha_{j}}} \right) \beta_{i}\lambda \hat{\tilde{g}}_{i}}_{\mathcal{A}_{n}\,:\,\text{adjoint contribution}} .
\end{split}
\label{eq:cumulative_contributions}
\end{equation}
Here, $\mathcal{G}_{n}$ denotes the cumulative generative contribution to the noisy vorticity state $\zeta_n$ up to step $n$ in forward indexing. 
It includes the amplified terminal noise $\ns_N$, the accumulation of the score directions, and the accumulation of the stochastic noise injected at every reverse-diffusion step. 
In contrast, $\mathcal{A}_{n}$ is the cumulative correction to $\zeta_n$ due to the adjoint likelihood gradient and contains the information supplied by the measurements and the governing dynamics. 
The conditionally generated flow sample is therefore the sum of the total cumulative generative and adjoint contributions at the end of the reverse process,
\begin{equation}
    \ns_0 = \mathcal{G}_0+\mathcal{A}_0,
\end{equation}
as visualized using the good prior in figure \ref{fig:fig16}.

For reference, the true initial vorticity field is shown in figure \ref{fig:fig16}a.  
The total adjoint contribution to the estimated initial vorticity field (figure \ref{fig:fig16}b) contains multi-scale coherent positive and negative vorticity structures that do not qualitatively resemble the reference initial state in panel (a).
Strikingly, the total generative contribution to the vorticity (figure \ref{fig:fig16}c) appears almost perfectly anti-correlated with the total adjoint contribution, indicating a tension between the dynamics-guidance term and the generative diffusion terms. 
This tension is also evident when the total contributions are filtered to retain only the low wavenumbers $k \leq 4$ or  $k \leq 8$.
This filtering additionally reveals that the large-scale vorticity structures of $\mathcal{A}_{0}$ are aligned with the reference vorticity field.
Hence, the adjoint and generative components do not independently reconstruct separate spatial scales of the state. 
The adjoint term provides the required large scale vorticity structures to ensure consistency with the measurements, whereas the generative contribution acts in the opposing direction, drawing the sampling process towards the distribution preferred by the learned turbulent prior.  
The conditional sample results from the sum of these two opposing contributions.
This interaction between the adjoint and the generative terms guides the sampling towards flow states on the turbulent attractor that satisfy the measurements, as visualized by the schematic in figure \ref{fig:fig0}.


We now quantify this balance at each wavenumber $k$ to relate this balance across scales to the leading observability modes $o_j$ from \S\ref{sec:amp_and_obs}. 
For two real-valued fields $a$ and $b$, we define the shell-averaged, normalized cross-spectral density as
\begin{equation}
    \Gamma_{a,b}(k)
    =
    \frac{
    \displaystyle\int_{\mathcal{S}_{k}}
    \mathcal{F}[a](\bm{k})\mathcal{F}[b]^{*}(\bm{k})
    \,\mathrm{d}^{2}\bm{k}
    }
    {
    \left[
    \displaystyle\int_{\mathcal{S}_{k}}
    \left|\mathcal{F}[a](\bm{k})\right|^2
    \,\mathrm{d}^{2}\bm{k}
    \displaystyle\int_{\mathcal{S}_{k}}
    \left|\mathcal{F}[b](\bm{k})\right|^2
    \,\mathrm{d}^{2}\bm{k}
    \right]^{1/2}
    },
\label{eq:cross_spectral_density}
\end{equation}
where
\begin{equation}
    \mathcal{S}_{k}
    =
    \left\{
    \bm{k}\in\mathbb{R}^{2}:
    k \leq |\bm{k}| < k+1
    \right\}.
\end{equation}
Since $a$ and $b$ are real physical fields, their Fourier coefficients satisfy
$\mathcal{F}[a](-\bm{k})=\mathcal{F}[a]^{*}(\bm{k})$ and
$\mathcal{F}[b](-\bm{k})=\mathcal{F}[b]^{*}(\bm{k})$. Hence, because $\mathcal{S}_{k}$ contains both $\bm{k}$ and $-\bm{k}$, the integrated cross-spectrum is real. The quantity $\Gamma_{a,b}(k)$ measures the alignment of the fields within each wavenumber shell, with $\Gamma_{a,b}(k)=1$ and $\Gamma_{a,b}(k)=-1$ corresponding to perfect alignment and anti-alignment, respectively.

\begin{figure}
    \centering
    \includegraphics[width=\linewidth]{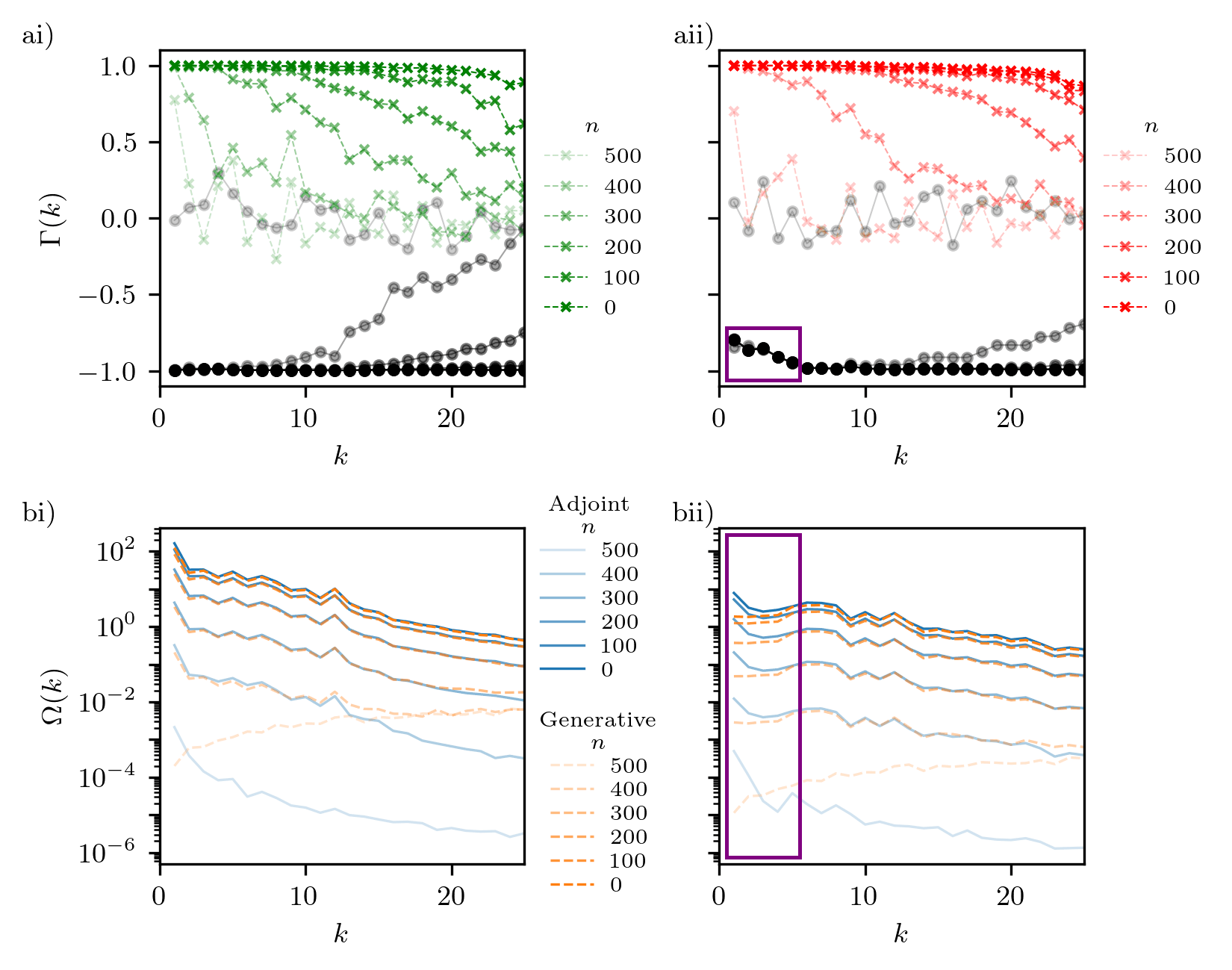}
    \caption{(a) The shell-averaged cross-spectral density $\Gamma(k)$ between the intermediate reverse-process estimate $\hat{\ns}_0$ and the reference initial vorticity field $\omega^R_0$ at selected $n$ using  (green, i) the good prior and (red, ii) the poor prior. The cross-spectral densities between the cumulative adjoint $\mathcal{A}_n$ and cumulative generative $\mathcal{G}_n$ contributions to the sampled vorticity field are shown by the black lines for each prior. The increasing opacity of the lines indicates more reverse diffusion steps taken i.e. smaller $n$ in forward indexing.  
    (b) The enstrophy spectra of (solid, blue) $\mathcal{A}_n$ and (dashed, orange) $\mathcal{G}_n$ at selected $n$ for the (i) good and (ii) poor prior.}
    \label{fig:fig17}
\end{figure}


We first compute the cross-spectral density of the intermediate denoised estimates from \eqref{eq:x0_hat} at selected diffusion times $n$ and the reference initial state $\omega_0^R$. 
Figure \ref{fig:fig17}a shows a progressive alignment between the estimated vorticity sample and the reference state for the (ai, green) good and (aii, red) poor learned prior models, where more transparent coloured lines indicate earlier states in the reverse process.
The large scales of the estimated vorticity sample are aligned with the reference flow first, after which progressively smaller scales are reconstructed as the reverse process proceeds. 
The large scales become aligned with the reference notably earlier when the poor turbulent prior is used, indicating that $\mathcal{A}_n$ is able to dominate $\mathcal{G}_n$ more rapidly at the large scales when the prior is poor.

\begin{figure}
    \centering
    \includegraphics[width=0.5\linewidth]{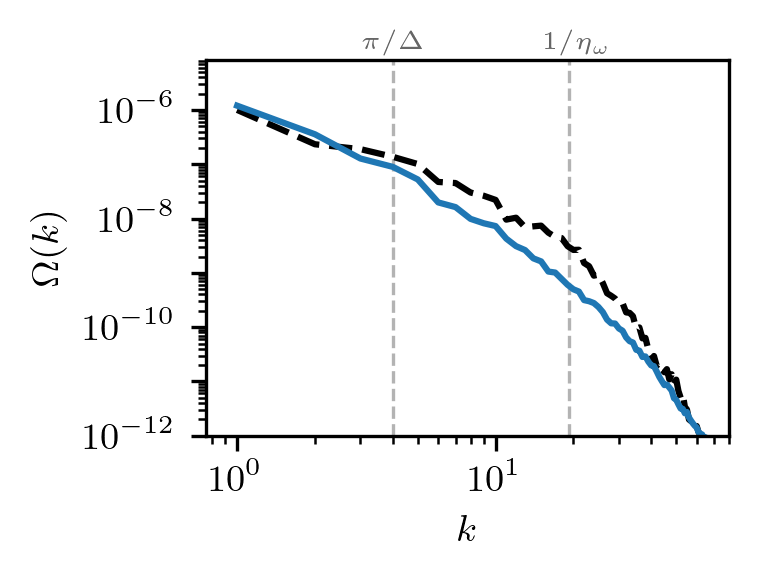}
    \caption{The spectra of (blue) the leading five observability modes $o_j$ and (black, dashed) the reference vorticity field $\omega_0^R$ are plotted.}
    \label{fig:fig13_spectra}
\end{figure}

The larger scales likely align before the smaller scales as the leading observability modes $o_j$ from \S\ref{sec:amp_and_obs} are dominated by the low wavenumbers.
This is confirmed in figure \ref{fig:fig13_spectra}, as the spectrum of the leading $o_j$ decays more quickly than the enstrophy spectrum of the reference vorticity field $\omega_0^R$ for scales smaller than the measurement length scale.
We have normalized $\omega_0^R$ here to enable comparisons with the normalized $o_j$.
As the observability modes can be more easily estimated from the measurements, the reference flow state will be accurately characterized first in these observable directions, resulting in fast alignment predominantly in the larger scales.
The dominance of the low wavenumbers in the enstrophy spectra of the observability modes is unsurprising, as small scales will dissipate more quickly before they can be strongly observed by the sensors.

To investigate the balance between $\mathcal{A}_n$ and $\mathcal{G}_n$ across spatial scales throughout the reverse sampling process, the cross-spectral densities between $\mathcal{A}_{n}$ and $\mathcal{G}_{n}$ at selected diffusion steps $n$ are shown by the black lines in figure \ref{fig:fig17}a.
The enstrophy spectra of $\mathcal{A}_{n}$ and $\mathcal{G}_{n}$ are also shown in figure \ref{fig:fig17}b to understand the strength of each cumulative contribution across spatial scales.
Again, more transparent lines indicate earlier states in the reverse process.


For the good prior, a pronounced anti-correlation between $\mathcal{A}_{n}$ and $\mathcal{G}_{n}$ is evident across all the scales in panel (ai), as expected from their visualizations in figure \ref{fig:fig16}.
The anti-correlation between $\mathcal{A}_{n}$ and $\mathcal{G}_{n}$ appears first at the large scales, after which the smaller scales become anti-correlated.
The enstrophy spectra of $\mathcal{A}_{n}$ and $\mathcal{G}_{n}$ indicate that the two cumulative contributions contain a large but slightly different amount of energy in the large scales.
The interpretation of this interaction between $\mathcal{A}_{n}$ and $\mathcal{G}_{n}$ is that the observability of the large scales is important in setting the correct adjoint direction.
The adjoint term then imposes a large step in this direction.
The generative direction opposes this large step to pull the low wavenumbers back to realistic enstrophy levels consistent with the turbulent attractor.
As such, the leading observability modes are key in determining the direction of the adjoint term, but not necessarily its magnitude, when the good prior is used.


Qualitatively different behaviour is evident at the large scales for the poor prior, as highlighted by the purple boxes in figure \ref{fig:fig17}. 
The large scales of $\mathcal{A}_{n}$ and $\mathcal{G}_{n}$ are not perfectly anti-correlated at any stage throughout the reverse process.
The adjoint correction therefore continually supplies the directions that are absent, or only weakly represented, in the poor generative model.
The large scales of $\mathcal{A}_{n}$ also have more energy than $\mathcal{G}_{n}$ throughout the reverse process, compensating for the deficient large-scale enstrophy content of the unconditionally generated vorticity samples.
The enstrophy spectrum of the total adjoint contribution $\mathcal{A}_{0}$ with the poor prior is an order of magnitude smaller than $\mathcal{A}_{0}$ with the good prior.
The implication here is that the observability of $\omega_0^R$ from the measurements is responsible for both the direction and magnitude of the large scales of the sampled vorticity fields when the poor prior is used.
These results show that a high-quality prior across all turbulent scales is not strictly necessary for successful assimilation. 
Measurements of a turbulent flow and knowledge of the Navier-Stokes equations can substantially correct the observable scales of an imperfect turbulent prior.

\section{Conclusion}
\label{sec:conclusion}

Sparse measurements do not generally determine a unique turbulent trajectory when they are assimilated into a numerical model of the turbulence.
Understanding the flow structures that are least observable from the measurements is challenging in turbulent flows, where chaotic dynamics and multi-scale interactions obscure how a flow structure will evolve and be observed at sparse sensor locations. 
A single conventional 4DVar solution cannot characterize the unobservable flow components that are weakly constrained by the measurements, and its deterministic nature cannot account for the existence of non-unique solutions to the data assimilation problem.

We present a dynamics-guided generative sampler that enables the identification of the unobservable flow modes from the measurements.
The sampler guides a learned prior of the turbulent flow with adjoint variational data assimilation to generate physically realistic flow fields that, when evolved using the Navier-Stokes equations, reproduce the available observations. 
Each sample is a draw from the posterior distribution of turbulent flow states conditional on the observed measurements.
Characterizing this posterior distribution with an ensemble of samples can identify the unobservable flow modes and non-unique solutions of the assimilation problem. 

As a smoother, the dynamics-guided generative sampler is two orders of magnitude more accurate than the classical adjoint-variational approach in two-dimensional Kolmogorov flow.
The resulting dynamics-guided samples are more physically realistic, and accurately reproduce the true enstrophy spectrum down to scales far below the Kraichnan length scale.
The uncertainty of the estimated vorticity field is shown to be a good proxy for the magnitude of the residual from the reference solution of the assimilation problem.
We also demonstrated that adjoint guidance can compensate for deficiencies in the observable scales of the learned turbulent prior.

When observing two-dimensional Kolmogorov flow at $Re = 400$ with sufficient spatio-temporal measurement resolution, the dynamics-guided generative sampler identifies a single cluster of DA solutions.
The most unobservable flow structures from the measurements are computed from an ensemble of solutions within this single cluster.
Three physical mechanisms are identified to explain the unobservability of these flow structures, including a lack of interaction with the sensors, strong vorticity-gradient production and alignment with strain-dominated slow flow regions. 
The unobservable modes are effectively orthogonal to the leading observability modes and the leading linear instability modes, offering another perspective on why the unobservable modes are difficult to interpret from the measurements.
In contrast, an absence of ensemble spread within the dominant vortex cores indicates that these structures can be accurately observed from the coarse measurements.

In a sparser measurement configuration, we discover a set of non-unique solutions that are consistent with the same set of spatio-temporal observations.
We show that two distinct clusters of solutions can be identified from this set of solutions: one which corresponds to the true solution and another that exhibits slightly stronger dissipation rates.
More dramatically, we also discover a number of high-dissipation solutions that do not at all resemble the true solution and cannot be clustered, but all still reproduce the measurements.
These unclustered solutions are also realistic flow states, and exhibit dissipation and production rates consistent with the turbulent attractor. 
These non-unique DA solutions confirm the existence of multi-modal posterior distributions in turbulent data assimilation problems.


The results demonstrate that generative diffusion, when guided by the Navier-Stokes equations, can generate realistic turbulent flow states that accurately reproduce available measurements.
The stochasticity of the method can be exploited to study the unobservable modes and to identify non-unique solutions of the data-assimilation problem.
Future studies should apply these techniques to wall turbulence and experimental sensing configurations.
Such efforts will enable the investigation of the unobservable flow structures associated with practical turbulence measurements.


\begin{bmhead}[Acknowledgements]

AI assisted in the preparation of the schematic figures \ref{fig:fig0} and \ref{fig:unet}. The authors take full responsibility for the results herein.

\end{bmhead}

\begin{bmhead}[Funding]
    
\end{bmhead}

\begin{bmhead}[Declaration of interests]
The authors report no conflict of interest.
\end{bmhead}






\begin{appen}

\section{Network implementation}
\label{app:network}

\subsection{Architecture}

\begin{figure}
    \centering
    \includegraphics[width=0.9\linewidth]{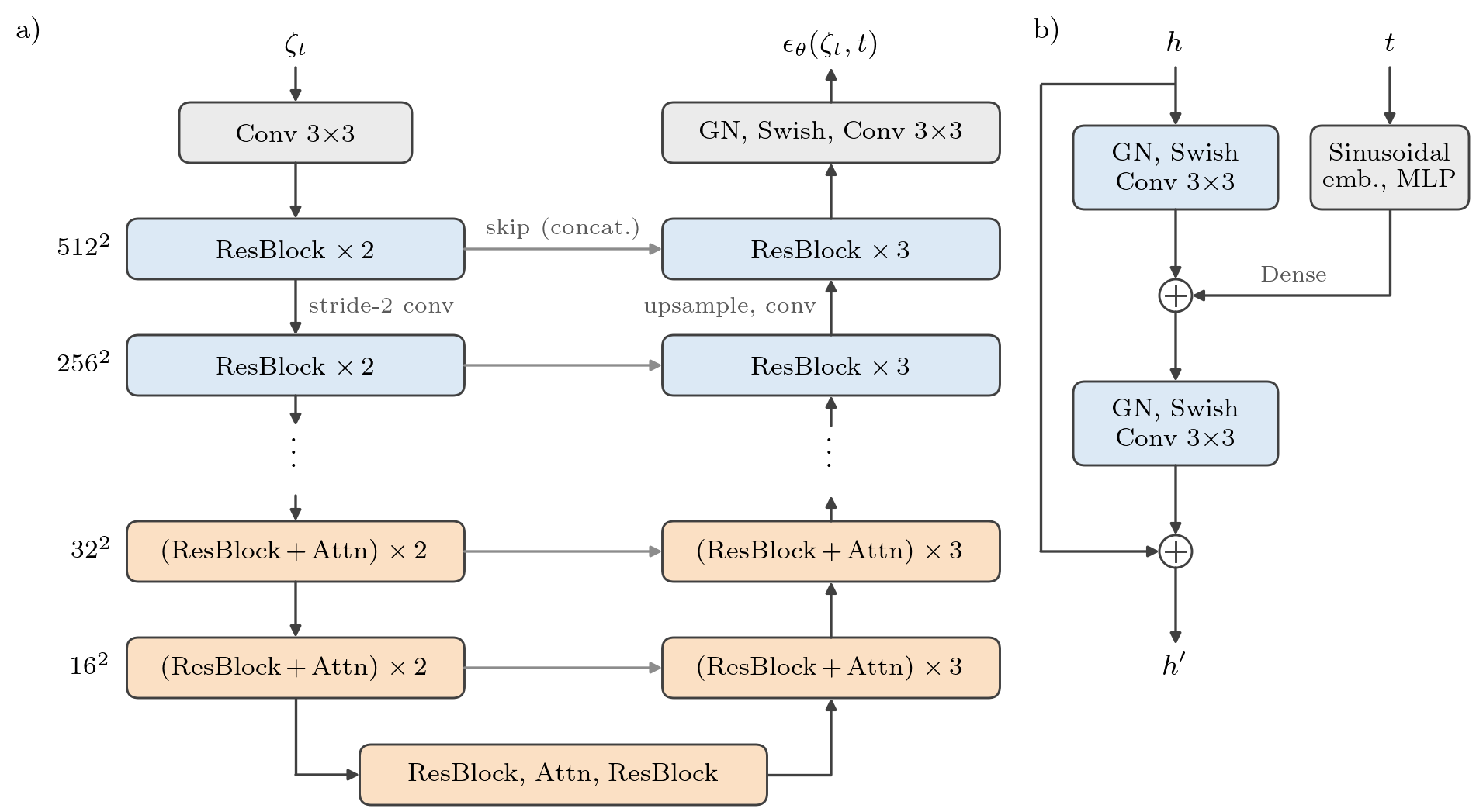}
    \caption{Schematic of the de-noising network. (a) The U-Net architecture used, where all levels have 64 channels, and all $3\times3$ convolutions use circular padding. Blue blocks are residual blocks, while orange blocks also contain self-attention. (b) Residual block, with the diffusion timestep embedding added between the two convolutions. `GN' stands for group normalization.}
    \label{fig:unet}
\end{figure}

The architecture of the de-noising network, shown in figure~\ref{fig:unet}, is adapted from \citet{ho2020} who employ a U-Net architecture \citep{ronneberger2015}, with skip connections between the contracting and expanding paths.
Periodic convolutions are implemented by circular padding prior to each convolutional layer. 
The input is first passed through a $3\times3$ convolution.
The contracting path consists of two residual blocks at each resolution level, followed by downsampling through a stride-two convolution. 
Each residual block consists of two $3\times3$ convolutions, with group normalization and Swish activations preceding each convolution, and a sinusoidal embedding of the diffusion timestep, passed through a multilayer perceptron, is injected between the two convolutions.
The expanding path mirrors this structure with three residual blocks at each resolution level, using nearest-neighbour upsampling followed by a convolution and concatenating the corresponding skip connections.
The inputs are downsampled to $16^2$ resolution.
Self-attention blocks are included after each residual block at the lowest two resolutions. 
The bottleneck of the architecture consists of a residual block, followed by a self-attention block, followed again by a residual block. 
The final output is obtained using group normalization, a Swish activation, and a $3\times3$ convolution.
The channel width at each resolution is set to 64, and eight groups are used for group normalization.

\subsection{Data generation}

A dataset of vorticity fields was constructed at $Re = 400$ by sampling long flow trajectories. 
Four trajectories of length $2.5\times 10^4$ were sampled at intervals of one advective time unit, yielding $N_S=10^5$ snapshots.
An initial transient of 50 time units was discarded from each trajectory, such that the training data were drawn from the turbulent attractor.
10\% of this training data was reserved as a validation set. 
A separate test data set was constructed similarly, from which the snapshots and trajectories for the assimilation experiments were sampled.

\subsection{Training}

The turbulent priors were trained on standardized flow states $\omega_i / \omega_{rms}$, where $\omega_{rms}$ is the ensemble and spatially averaged root-mean-square vorticity.
The denoised intermediate vorticity fields $\hat{\ns}_0$ and final generated vorticity samples $\omega_0$ are unstandardized for time evolution in the assimilation and for analysis, respectively. 
Each diffusion model network was trained for 300 epochs with the Adam optimizer \citep{kingma2017adam} with an initial learning rate of $10^{-4}$, and a batch size of 16. 
The training data were symmetry-augmented every epoch by randomly applying each of the three symmetry operations (translation, shift-reflect and rotation) of Kolmogorov flow \citep{cleary2025}.
The exponential moving average (EMA) of the network weights was used for inference as is standard practice when training diffusion models \citep{ho2020}, with a decay factor of $0.999$.
The noise schedule of the forward process followed a linear schedule as is standard, with $\beta_n$ increasing from $10^{-4}$ to $0.04$ over $N = 500$ steps. 



\section{Ensemble averaging analysis}
\label{app:ens_avg}

We evaluate whether ensemble averaging of the assimilated flow states can improve the accuracy of the estimation, i.e.\,reduce the error in identifying the true flow state. 
If the ensemble members exhibit independent or oppositely signed deviations from the true flow state along the unobservable modes $\phi_j$ presented in \S\ref{sec:uq}, then averaging can reduce these deviations and yield a more accurate estimate. 
Conversely, if all samples share a common bias along an unobservable mode, their mean retains that bias. 
We therefore project the residual of the mean reconstruction $\overline{r}_0 = \overline{\omega}^{*}_0 - \omega^{R}_0$ and the residuals of each ensemble member $r_0^i$ onto the unobservable flow modes $\phi_j$. 

The improvement due to ensemble averaging for the full field is defined by
\begin{equation}
  \gamma = \frac{\| \overline{r}_0 \|}{\sqrt{\overline{\| r_0^i \|^2}}},
\end{equation}
where the overline $\overline{\bullet}$ again denotes an average over the $i = 1, \dots, N_{ens}$ ensemble members.
Since the anomalies $\breve{\omega}^{*i}_0 = \omega^{*i}_0 - \overline{\omega}^{*}_0$ average to zero and $r_0^i = \overline{r}_0 + \breve{\omega}^{*i}_0$, the total reduction in mean-square error achieved by averaging is $\overline{\| r_0^i \|^2} - \| \overline{r}_0 \|^2 = \| \sigma^*_0 \|^2$, the squared $L_2$ norm of the ensemble standard-deviation field in figure \ref{fig:fig12}.
We denote the projection of $r_0^i$ onto $\phi_j$ by $c_{ij} = \langle r_0^i, \phi_j \rangle$, and the projection of $\overline{r}_0$ onto $\phi_j$ by $\overline{c}_j = \langle \overline{r}_0, \phi_j \rangle$.
We define the improvement along each unobservable mode by
\begin{equation}
  \gamma_j = \frac{|\overline{c}_j|}{\sqrt{\overline{c_{ij}^2}}},
  \label{eq:gamma_j}
\end{equation}
which is the error of the ensemble mean along $\phi_j$ relative to the root-mean-square error of the members along $\phi_j$.

The total reduction in error $\| \sigma^*_0 \|^2$ is distributed across the unobservable modes in proportion to the ensemble variance they explain.
We can show this distribution of the total error by expressing $\| \sigma^*_0 \|^2$ in terms of projections of ensemble anomalies $\breve{\omega}^{*i}_0$ along $\phi_j$,
\begin{equation}
    \| \sigma^*_0 \|^2 = \overline{\| \breve{\omega}^{*i}_0 \|^2} =  \sum_k \overline{\langle \breve{\omega}^{*i}_0, \phi_k \rangle^2},
\end{equation}
where the second equality follows from the orthonormality of the $\phi_j$ and the fact that the $\phi_j$ span the ensemble anomalies.
By the definition of the SVD of the anomaly matrix $A$ in \eqref{eq:ensemble_anomalies}, each projection is $\overline{\langle \breve{\omega}^{*i}_0, \phi_k \rangle^2} = s_k^2 / N_{ens}$.
It then follows that
\begin{equation}
    \| \breve{\omega}^{*i}_0 \|^2 = \frac{1}{N_{ens}}\sum_k s_k^2 ,
\end{equation}
such that a fraction $s_j^2 / \sum_k s_k^2$ of the total reduction lies along unobservable mode $\phi_j$.

\begin{table}
    \centering
    \begin{tabular}{l|ccccc}
     & $\phi_1$ & $\phi_2$ & $\phi_3$ & $\phi_4$ & $\phi_5$ \\
    \hline
    $\gamma_j$ & 0.46 & 0.75 & 0.20 & 0.89 & 0.87 \\
    \end{tabular}
    \caption{Improvement of the ensemble-mean reconstruction $\overline{\omega}^{*}_0$ along the five leading unobservable modes $\phi_j$, where $\gamma_j$ is defined in \eqref{eq:gamma_j}.}
    \label{tab:tab2}
\end{table}

We find that $\gamma = 0.74$ when averaging over the $N_{ens} = 100$ samples, such that the error of the ensemble mean over the full field is approximately $26\%$ smaller than the root-mean-square error of the individual members.
Table \ref{tab:tab2} shows that the relative improvement along each unobservable mode varies strongly across the leading five modes.
Along $\phi_1$ and $\phi_3$ the members scatter on both sides of the reference, so the ensemble mean is considerably more accurate than a typical member as shown by $\gamma_1 = 0.46$ and $\gamma_3 = 0.20$.
In contrast, the members share a common bias along $\phi_4$ and $\phi_5$ that averaging cannot correct as $\gamma_4 = 0.89$ and $\gamma_5 = 0.87$, and the ensemble mean is only slightly more accurate than a typical member.
Each of the leading unobservable modes accounts for only $s_j^2 / \sum_k s_k^2 \sim 5\%$ of the total reduction, and together the five leading directions account for ${\sim}23\%$.
The remainder of this total reduction is then spread across the remaining lower-variance unobservable modes.

\end{appen}

\bibliographystyle{jfm}
\bibliography{bib}

\end{document}